\documentclass{l4dc2026}
\makeatletter
\def\ps@jmlrtps{\let\@mkboth\@gobbletwo
  \def\@oddhead{}\let\@evenhead\@oddhead
  \def\@oddfoot{\@titlefoot}\let\@evenfoot\@oddfoot}
\makeatother

\usepackage{times}
\usepackage{mathtools}
\usepackage{mathrsfs}
\usepackage{float} %
\usepackage{tikz}
    \usetikzlibrary{arrows.meta,positioning,calc,hobby}

\newcommand{\SimDataDir}{Data/}
\input{Figures/Sim_Plots}
\input{Figures/Sim_Snapshots}
\renewcommand\SimLegendUnicyclePaths{\SimLegend{%
  \addlegendimage{sim random}\addlegendentry{Random}
  \addlegendimage{sim nofilter}\addlegendentry{Unfiltered}
  \addlegendimage{sim cbf}\addlegendentry{CBF}
  \addlegendimage{sim dir}\addlegendentry{DIR-CBF II}
  \addlegendimage{sim ref}\addlegendentry{Reference}
  \addlegendimage{sim safeset}\addlegendentry{Safe Set Boundary}}}

\newcommand{\Ecal}{\mathscr{E}}
\newcommand{\Tcal}{\mathscr{T}}
\newcommand{\Fbold}{\boldsymbol{\mathcal{F}}}
\newcommand{\Gbold}{\boldsymbol{\mathcal{G}}}
\newcommand{\bmc}[1]{{\boldsymbol{\mathcal{#1}}}}
\newcommand{\Mlo}[1]{\underline{\mathcal{M}}_{#1}}
\newcommand{\Mhi}[1]{\overline{\mathcal{M}}_{#1}}
\newcommand{\Rf}{\mathcal{R}^{\mathbf{f}_\mathcal{A}}} %
\newcommand{\RG}{\mathcal{R}^{\mathbf{G}_\mathcal{A}}} %
\newenvironment{proofof}[1]{\par\noindent{\bfseries\upshape Proof of #1.\ }}{\jmlrQED}
\newenvironment{proofsketch}{\par\noindent{\itshape Proof sketch.\ }}{\jmlrQED}
\newenvironment{proofhere}{\par\noindent{\itshape Proof.\ }}{\jmlrQED} %

\makeatletter
\newcommand{\SeparateTheorem}[2]{%
  \expandafter\let\csname #1\endcsname\relax
  \expandafter\let\csname end#1\endcsname\relax
  \expandafter\let\csname c@#1\endcsname\relax
  \newtheorem{#1}{#2}}
\makeatother
\SeparateTheorem{lemma}{Lemma}
\SeparateTheorem{proposition}{Proposition}
\SeparateTheorem{corollary}{Corollary}
\SeparateTheorem{definition}{Definition}
\SeparateTheorem{remark}{Remark}

\newlength{\figW}
\newlength{\figH}
\newcommand{\ChannelFigWidth}{0.58\linewidth}
\newcommand{\ChannelFigHeight}{0.27\linewidth}
\newcommand{\ChannelFigFont}{\footnotesize}

\title[On-the-Fly DIR-CBFs]{Differential-Inclusion-Robust Control Barrier Functions for Safe Control with On-the-Fly Learning}

\author{%
 \Name{Ali Mesbah} \Email{ali.mesbah@angstrom.uu.se}\\
 \Name{Christos K. Verginis} \Email{christos.verginis@angstrom.uu.se}\\
 \addr Department of Electrical Engineering, Uppsala University, Uppsala, Sweden%
}

\begin{document}

\maketitle

\begin{abstract}%
    Operating a system safely requires knowing its dynamics, yet learning its dynamics requires operating it. We consider the safety of nonlinear control-affine systems whose drift and input vector fields are unknown except for local bounds on their Lipschitz constants, with information gathered only along the current trajectory, i.e., on the fly. We introduce differential-inclusion-robust control barrier functions (DIR-CBFs), which impose the barrier condition for every vector field in an interval-valued differential inclusion. As a safety filter for a nominal controller, a DIR-CBF yields a quadratic program that relies on each input only while the inclusion fixes the sign of its effect on the barrier, and that admits an explicit solution when the inputs are weighted independently. The inclusion is learned by an existing interval-arithmetic algorithm and is guaranteed to contain the true dynamics. Since the inclusion can only shrink as data accumulate, a DIR-CBF remains a DIR-CBF for every later inclusion, and controllers recomputed on the fly render the safe set forward invariant. In contrast to related works, which use this algorithm with state derivative measurements, we instead use difference quotients whose error is bounded by the assumed Lipschitz constants alone, so that the guarantees hold under discontinuous inputs. Simulations of a planar vehicle with misaligned actuation and of a unicycle in an unknown flow field show certification from the outset when side information on the input vector fields is available, and along the trajectory otherwise.%
\end{abstract}

\begin{keywords}%
    Control barrier functions, safe learning, learning on the fly, differential inclusions, interval analysis, data-driven control%
\end{keywords}

\section{Introduction}\label{sec:intro}
    Autonomous systems are increasingly expected to operate in conditions their designers did not anticipate, such as a vehicle with a damaged actuator or a robot in an unfamiliar environment. A model identified beforehand is then no longer reliable, and there may be no opportunity to learn a new one before acting. Any information about the dynamics must therefore be inferred during operation. Yet the system is still required to remain safe.

    Control barrier functions (CBFs) enforce safety, understood as forward invariance of a set \citep{nagumo1942lage, blanchini2015set}, through a condition that is affine in the input and can therefore be imposed at runtime by a quadratic program (QP) that minimally modifies a nominal controller \citep{ames2017cbfqp, ames2019cbf}. The condition depends on the drift and input vector fields through their Lie derivatives, so the guarantee is only as good as the model. We consider the extreme case in which neither vector field is known and the only information about the dynamics is what the system reveals along its current trajectory, i.e., on the fly \citep{ornik2020learning, djeumou2023onthefly}. The guarantee must then hold deterministically with scarce, closed-loop data, and uncertainty in the input vector fields can hide the sign of an input's effect on the barrier, so that the controller loses authority over the constraint.

    \paragraph{Related work.}
    Existing CBF methods for uncertain dynamics rely on nominal models, disturbance bounds, parameterizations, or probabilistic priors, none of which are available here. Robust CBFs impose the barrier condition in the worst case over a known disturbance bound \citep{jankovic2018robust} or over a differential inclusion around a nominal model by enumerating its vertices \citep{emam2022data}, or quantify the loss of safety under bounded perturbations \citep{xu2015robustness, kolathaya2019issf, alan2023iss}; others estimate the disturbance online \citep{das2022robust, alan2023disturbance, das2025robust}, adapt a structured parametric uncertainty \citep{taylor2020adaptive}, learn the model uncertainty or the certificate from data \citep{taylor2020learning, choi2020reinforcement, robey2020learning}, or use Gaussian-process models with high-probability guarantees \citep{jagtap2020gp, castaneda2021pointwise, dhiman2023control}, which \citet{capone2025learning} combine with exploration along a single trajectory whenever the filter is infeasible. Funnel control has been combined with CBFs in an adaptive design for an unknown drift and an input matrix of known structure with unknown parameters \citep{verginis2023funnel}, a structure we do not require, and in a model-free design that requires the input gain of the constraint to be positive definite \citep{lanza2025modelfree}, a sign condition that we instead detect from data, channel by channel. Closest to the monotonicity exploited here are barrier functions coupled with set-membership identification of a parameter vector \citep{lopez2021racbf, cohen2022duality}, whose robust barrier condition persists as new data shrink the parameter set. \citet{cohen2022duality} use integral, derivative-free data and reformulate this condition by linear-programming duality so that the filter remains a QP, but without guaranteeing its feasibility. Our shrinking object is instead a state-dependent interval-valued map, which is a nonparametric set-membership estimate \citep{milanese2004set} without regressors or a nominal model. Its nestedness must be proved, since the enclosures at different data points are recomputed from one another through the Lipschitz constants. \citet{jin2023robustdatadriven} bound the rate of change of the barrier function directly by Lipschitz interpolation of offline data, with a safe input set that grows with the data. As this bound is not affine in the input, the filter splits into one program per data point, whereas our control-affine setting yields a single QP.

    Learning just enough about the local dynamics during a single run to act on them goes back to the myopic control of \citet{ornik2020learning}, and \citet{ahmadi2020safe} certify finite-horizon safety of a time-indexed inclusion fitted to a single trajectory under bounds on its regularity, with barrier certificates computed offline by sum-of-squares programming. We use the over-approximation algorithm of \citet{djeumou2021onthefly, djeumou2023onthefly}, which builds from a single trajectory an interval-valued differential inclusion containing the unknown vector field; see also \citet{djeumou2022learning}. \citet{verginis2021learning} combine this algorithm with reciprocal barriers for relative degree one, collapsing the interval to a point estimate of the input matrix, which requires a smallness condition on the estimation error near the boundary, and handling loss of control authority by switching to progressively smaller safe sets. We instead retain the full inclusion and impose the barrier condition in the worst case over it. Finally, the algorithm requires derivative measurements with known error bounds. \citet{yap2026differentiator} obtain them from a uniform robust exact differentiator \citep{cruzzavala2011uniform} and use the resulting inclusion in nonlinear model predictive control, assuming bounds on the vector fields, their gradients and the input rate. Robust differentiators need such regularity of the measured signal \citep{levant1998robust, cruzzavala2019levant}, which is not satisfied under the discontinuous controllers that typically result from on-the-fly learning updates.

    \paragraph{Contributions.}
    We develop safety filters for nonlinear control-affine systems whose drift and input vector fields are unknown except for local bounds on their Lipschitz constants, using only data collected along the current trajectory. Specifically, (i)~for constraints of relative degree one, we introduce differential-inclusion-robust CBFs (DIR-CBFs), which impose the barrier condition for every vector field in an interval-valued differential inclusion. We characterize robust control authority channel-wise through the midpoint and radius of each Lie-derivative interval, and show that, as a safety filter, a DIR-CBF yields a QP whose solution is explicit for diagonal weights. (ii)~We show that the inclusions learned by the algorithm of \citet{djeumou2021onthefly} are pointwise nested as data accumulate, so that the DIR-CBF property and the admissible input sets persist, which yields forward invariance of the safe set under controllers recomputed on the fly. (iii)~Extending a finite-difference bound of \citet{ornik2020learning} to inputs that vary within the differencing window, we replace the derivative measurements required by this algorithm with difference quotients whose error is bounded using only the Lipschitz constants it already assumes, so that the guarantees hold under discontinuous inputs. (iv)~We illustrate the approach on a planar vehicle with misaligned actuation and on a unicycle in an unknown flow field.

    \paragraph{Notation.}
    $\bar{\mathbb{N}} \triangleq \mathbb{N} \cup \{0\}$, $\textup{Int}(\mathcal{S})$ and $\partial\mathcal{S}$ are the interior and boundary of a set $\mathcal{S} \subseteq \mathbb{R}^n$, $\|\cdot\|$ and $\|\cdot\|_1$ are the Euclidean and 1-norms, $\|\mathbf{v}\|_\mathbf{H} \triangleq (\mathbf{v}^\top \mathbf{H} \mathbf{v})^{1/2}$ for symmetric positive definite $\mathbf{H}$, written $\mathbf{H} \succ 0$, and $|\cdot|$, $\textup{sgn}$ and $(s)_+ \triangleq \max(s, 0)$ act componentwise, as do inequalities between vectors. The gradient $\nabla h \in \mathbb{R}^n$ of $h : \mathbb{R}^n \to \mathbb{R}$ is a column vector with components $\partial_k h$. For $\mathbf{f} : \mathbb{R}^n \to \mathbb{R}^n$ and $\mathbf{G} : \mathbb{R}^n \to \mathbb{R}^{n \times m}$ with columns $\mathbf{g}_\ell$, $\mathcal{L}_\mathbf{f} h \triangleq \nabla h^\top \mathbf{f}$ and $\mathcal{L}_\mathbf{G} h \triangleq \nabla h^\top \mathbf{G} = [\mathcal{L}_{\mathbf{g}_1} h \; \cdots \; \mathcal{L}_{\mathbf{g}_m} h]$ are the Lie derivatives. An extended class-$\mathcal{K}_\infty$ function is a continuous, strictly increasing $\alpha : \mathbb{R} \to \mathbb{R}$ with $\alpha(0) = 0$ and $\alpha(s) \to \pm\infty$ as $s \to \pm\infty$. $\mathbb{IR}$ is the set of compact intervals $[\underline{a}, \bar{a}] \subset \mathbb{R}$, and $\mathbb{IR}^n$, $\mathbb{IR}^{n \times m}$ are the sets of interval vectors and matrices, with arithmetic, inclusion and intersection taken componentwise \citep{moore1966interval}. The abbreviation a.e.\ stands for almost every or almost everywhere.

\section{Problem Formulation}\label{sec:problem}
        Consider the control-affine system
        \begin{equation}\label{eq:system}
            \dot{\mathbf{x}} = \mathbf{f}(\mathbf{x}) + \mathbf{G}(\mathbf{x}) \mathbf{u},
        \end{equation}
        with measured state $\mathbf{x} \in \mathbb{R}^n$, input $\mathbf{u} = [u_\ell] \in \mathbb{R}^m$, and \emph{unknown}, locally Lipschitz $\mathbf{f} = [f_k] : \mathbb{R}^n \to \mathbb{R}^n$ and $\mathbf{G} = [g_{k\ell}] : \mathbb{R}^n \to \mathbb{R}^{n \times m}$, whose $\ell$-th column $\mathbf{g}_\ell$ we call the $\ell$-th \emph{input channel}, through which $u_\ell$ acts. No rank condition is imposed on $\mathbf{G}$, so underactuated systems are admissible. As part of our results concern switching feedback, solutions of \eqref{eq:system} are understood in the sense of Carath\'eodory \citep{filippov1988differential, cortes2008discontinuous}; see Appendix~\ref{app:proofs}. Under a feedback $\mathbf{u} = \boldsymbol{\pi}(t, \mathbf{x})$ defined on $[0, \infty) \times \mathcal{D}$, with $\mathcal{D} \subseteq \mathbb{R}^n$ open, that is piecewise continuous in $t$ and locally Lipschitz in $\mathbf{x}$, uniformly in $t$ on bounded intervals, the closed loop has a unique maximal solution $\mathbf{x} : [0, t_{\max}) \to \mathcal{D}$ for every $\mathbf{x}(0) \in \mathcal{D}$, and such a solution is said to be \emph{forward complete} if $t_{\max} = \infty$. The state is to remain in the closed \emph{safe set}
        \begin{equation}\label{eq:Cset}
            \mathcal{C} \triangleq \{ \mathbf{x} \in \mathbb{R}^n : h(\mathbf{x}) \geq 0 \},
        \end{equation}
        with $h$ continuously differentiable and $\nabla h(\mathbf{x}) \neq \mathbf{0}$ whenever $h(\mathbf{x}) = 0$. The safe set is said to be \emph{forward invariant} for the closed loop if $\mathcal{C} \subseteq \mathcal{D}$ and every maximal solution with $\mathbf{x}(0) \in \mathcal{C}$ remains in $\mathcal{C}$ on $[0, t_{\max})$. The goal is to design a controller rendering $\mathcal{C}$ forward invariant using only information about $(\mathbf{f}, \mathbf{G})$ collected along the current trajectory. Were $(\mathbf{f}, \mathbf{G})$ known, it would suffice that $h$ be a CBF \citep{ames2019cbf}, i.e., that for some extended class-$\mathcal{K}_\infty$ function $\alpha$,
        \begin{equation}\label{eq:CBF}
            \sup_{\mathbf{u} \in \mathbb{R}^m} \big[ \mathcal{L}_\mathbf{f} h(\mathbf{x}) + \mathcal{L}_\mathbf{G} h(\mathbf{x})\, \mathbf{u} \big] > -\alpha\big(h(\mathbf{x})\big) \qquad \forall\, \mathbf{x} \in \mathcal{C},
        \end{equation}
        in which case any locally Lipschitz feedback satisfying $\mathcal{L}_\mathbf{f} h + \mathcal{L}_\mathbf{G} h\, \mathbf{u} \geq -\alpha(h)$ on $\mathcal{C}$ renders it forward invariant.

\section{Main Results}\label{sec:main}
    The results in this section are developed in three steps. Section~\ref{subsec:worstcase} characterizes when the barrier condition holds for every vector field in a fixed inclusion, Section~\ref{subsec:learning} recalls how such inclusions are learned from a single trajectory and removes the need for derivative measurements, and Section~\ref{subsec:otf} combines the two into a safety guarantee for controllers recomputed on the fly as the inclusion is refined. Full proofs not given in this section can be found in Appendix~\ref{app:proofs}.

    \subsection{The Barrier Condition over an Interval Inclusion}\label{subsec:worstcase}
        Let $\bmc{F} : \mathbb{R}^n \to \mathbb{IR}^n$ and $\bmc{G} : \mathbb{R}^n \to \mathbb{IR}^{n \times m}$ be interval-valued maps, which together form an \emph{inclusion} $(\bmc{F}, \bmc{G})$ and whose values $\bmc{F}(\mathbf{x})$ and $\bmc{G}(\mathbf{x})$, called \emph{enclosures}, have endpoints $[\underline{f}_k, \bar{f}_k]$ and $[\underline{g}_{k\ell}, \bar{g}_{k\ell}]$. Let further $\bmc{G}_\ell$ be the $\ell$-th column of $\bmc{G}$. The effect of the inclusion on the barrier condition is captured entirely by the worst-case Lie derivatives\footnote{These have recently been called the upper and lower \textit{Mandalay derivatives} by \citet{jimenez2024mandalay}.}
        \begin{equation}\label{eq:worstcase}
            \begin{aligned}
                \Mlo{\bmc{F}} h &\triangleq \min_{\mathbf{f} \in \bmc{F}} \mathcal{L}_\mathbf{f} h = \textstyle\sum_{k=1}^n \min (\partial_k h \, \underline{f}_k, \partial_k h \, \bar{f}_k),\\
                \Mlo{\bmc{G}_\ell} h &\triangleq \min_{\mathbf{g} \in \bmc{G}_\ell} \mathcal{L}_{\mathbf{g}} h = \textstyle\sum_{k=1}^n \min (\partial_k h \, \underline{g}_{k\ell}, \partial_k h \, \bar{g}_{k\ell}),\\
                \Mhi{\bmc{G}_\ell} h &\triangleq \max_{\mathbf{g} \in \bmc{G}_\ell} \mathcal{L}_{\mathbf{g}} h = \textstyle\sum_{k=1}^n \max (\partial_k h \, \underline{g}_{k\ell}, \partial_k h \, \bar{g}_{k\ell}),
            \end{aligned}
        \end{equation}
        evaluated at $\mathbf{x}$, where the minimization over a box separates componentwise. We describe the interval $[\Mlo{\bmc{G}_\ell} h, \Mhi{\bmc{G}_\ell} h]$ of channel $\ell$, which contains $\mathcal{L}_{\mathbf{g}} h$ for every $\mathbf{g} \in \bmc{G}_\ell$, by its midpoint and radius,
        \begin{equation}\label{eq:midrad}
            \gamma_\ell \triangleq \tfrac{1}{2} \big( \Mhi{\bmc{G}_\ell} h + \Mlo{\bmc{G}_\ell} h \big), \qquad
            \rho_\ell \triangleq \tfrac{1}{2} \big( \Mhi{\bmc{G}_\ell} h - \Mlo{\bmc{G}_\ell} h \big) \geq 0,
        \end{equation}
        collected in the row vectors $\boldsymbol{\gamma} = [\gamma_\ell]$ and $\boldsymbol{\rho} = [\rho_\ell]$, and call channel $\ell$ \emph{usable} at $\mathbf{x}$ if $|\gamma_\ell(\mathbf{x})| > \rho_\ell(\mathbf{x})$, i.e., if the interval excludes zero, so that the sign of $\mathcal{L}_{\mathbf{g}_\ell} h$ is known, and \emph{adversarial} otherwise. Given an extended class-$\mathcal{K}_\infty$ function $\alpha$, let $\psi(\mathbf{x}, \mathbf{u}, \mathbf{f}, \mathbf{G}) \triangleq \mathcal{L}_\mathbf{f} h(\mathbf{x}) + \mathcal{L}_\mathbf{G} h(\mathbf{x})\, \mathbf{u} + \alpha(h(\mathbf{x}))$, so that $\psi \geq 0$ along the true dynamics is the CBF condition $\dot{h} \geq -\alpha(h)$, and let $b(\mathbf{x}) \triangleq \alpha(h(\mathbf{x})) + \Mlo{\bmc{F}} h(\mathbf{x})$.

        Since $\mathbf{f}$ and $\mathbf{G}$ appear in separate terms of $\psi$ and $\mathcal{L}_\mathbf{G} h\, \mathbf{u} = \sum_\ell \mathcal{L}_{\mathbf{g}_\ell} h\, u_\ell$, the minimization over the inclusion splits into one over $\bmc{F}$, which yields $b$, and one over each column $\bmc{G}_\ell$. For fixed $u_\ell$, the term $\mathcal{L}_{\mathbf{g}_\ell} h\, u_\ell$ is linear in $\mathcal{L}_{\mathbf{g}_\ell} h$, so its minimum is attained at $\Mlo{\bmc{G}_\ell} h$ if $u_\ell \geq 0$ and at $\Mhi{\bmc{G}_\ell} h$ otherwise. Hence, for every $\mathbf{x} \in \mathbb{R}^n$ and $\mathbf{u} \in \mathbb{R}^m$,
        \begin{subequations}\label{eq:OtF-CBF_IC}
            \begin{align}
                \min_{\substack{\mathbf{f} \in \bmc{F}(\mathbf{x})\\ \mathbf{G} \in \bmc{G}(\mathbf{x})}} \psi(\mathbf{x}, \mathbf{u}, \mathbf{f}, \mathbf{G})
                &= b(\mathbf{x}) + \sum_{\ell=1}^m \min\!\big(\Mlo{\bmc{G}_\ell} h(\mathbf{x})\, u_\ell,\ \Mhi{\bmc{G}_\ell} h(\mathbf{x})\, u_\ell\big) \label{eq:worstcase-endpoints}\\
                &= b(\mathbf{x}) + \boldsymbol{\gamma}(\mathbf{x})\, \mathbf{u} - \boldsymbol{\rho}(\mathbf{x})\, |\mathbf{u}|, \label{eq:worstcase-midrad}
            \end{align}
        \end{subequations}
        where the second equality follows from \eqref{eq:midrad}, since $\min\big((\gamma_\ell - \rho_\ell) u_\ell,\, (\gamma_\ell + \rho_\ell) u_\ell\big) = \gamma_\ell u_\ell - \rho_\ell |u_\ell|$. In this form, $\boldsymbol{\gamma} \mathbf{u}$ is the certainty-equivalent term, computed at the midpoints of the channel intervals, and $\boldsymbol{\rho} |\mathbf{u}|$ is the price of uncertainty, which penalizes each input in proportion to the radius of its channel's interval. Constraints of the above form arise from interval bounds on the input term \citep{jin2023robustdatadriven, pati2025rcbf}, and \eqref{eq:worstcase-midrad} is a standard midpoint-radius characterization of inputs satisfying an interval linear inequality for every admissible coefficient \citep[Theorem~2.25]{rohn2006solvability}; we use it because it makes plain when the constraint can be satisfied. A usable channel $\ell$ drives \eqref{eq:OtF-CBF_IC} to $+\infty$ along $u_\ell = r\, \textup{sgn}(\gamma_\ell)$, $r \to \infty$, whereas an adversarial channel contributes $\gamma_\ell u_\ell - \rho_\ell |u_\ell| \leq (|\gamma_\ell| - \rho_\ell) |u_\ell| \leq 0$, with equality at $u_\ell = 0$. The supremum of \eqref{eq:OtF-CBF_IC} over $\mathbf{u}$ is therefore $+\infty$ if some channel is usable, and $b$, attained at $\mathbf{u} = \mathbf{0}$, otherwise. So, the robust requirement $\sup_{\mathbf{u}} \min_{\mathbf{f}, \mathbf{G}} \psi \geq 0$, in which the controller commits first and the inclusion is resolved adversarially, holds if and only if some channel is usable or $b \geq 0$. The inputs achieving it form the \emph{robust admissible set}
        \begin{equation}\label{eq:Padm}
            P(\mathbf{x}) \triangleq \big\{ \mathbf{u} \in \mathbb{R}^m : b(\mathbf{x}) + \boldsymbol{\gamma}(\mathbf{x})\, \mathbf{u} - \boldsymbol{\rho}(\mathbf{x})\, |\mathbf{u}| \geq 0 \big\}.
        \end{equation}
        Imposing the robust requirement strictly, i.e., $\sup_{\mathbf{u}} \min_{\mathbf{f}, \mathbf{G}} \psi > 0$, yields the robust counterpart \citep{bental2009robust} of \eqref{eq:CBF}, which for a fixed input is the barrier condition for a differential inclusion \citep{maghenem2021sufficient}. Henceforth, a prime or superscript on $b$, $\boldsymbol{\gamma}$, $\boldsymbol{\rho}$ or $P$ indicates the inclusion with which it is formed, e.g., $P'$ for $(\bmc{F}', \bmc{G}')$.

        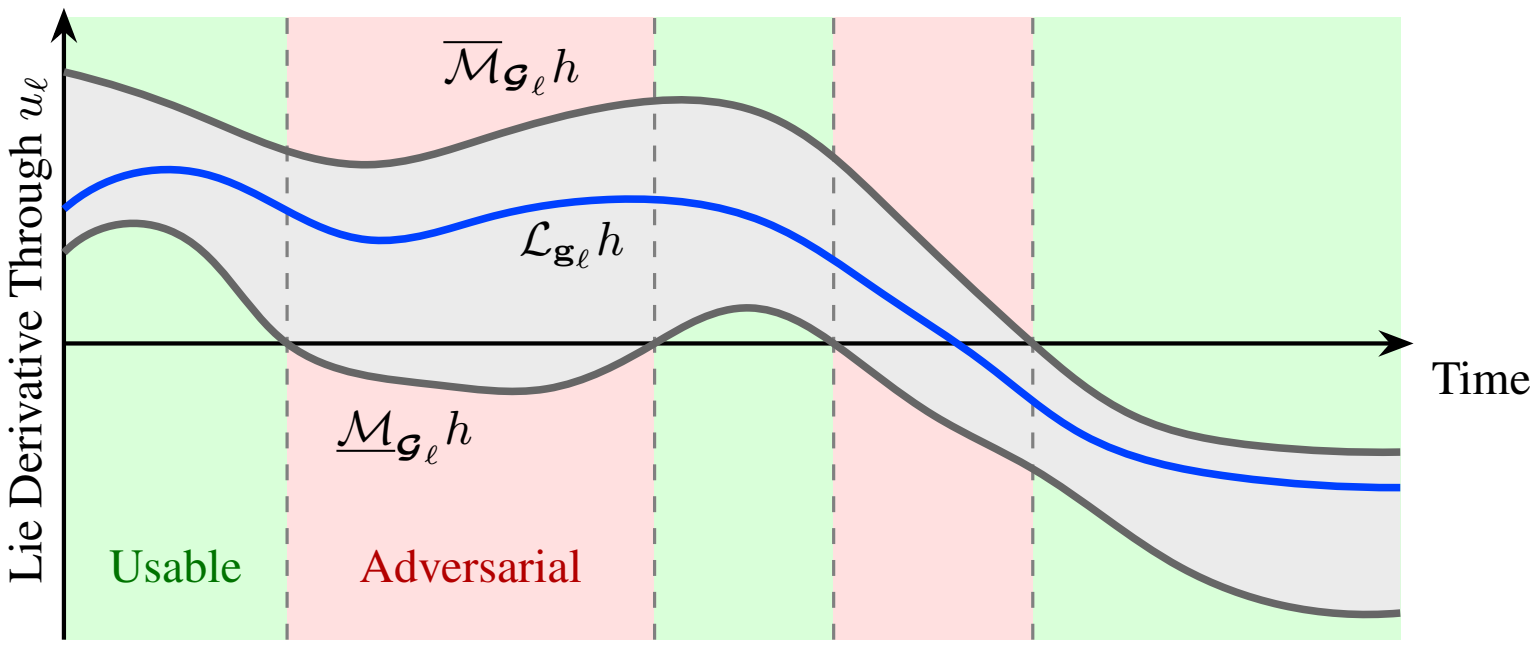
\begin{figure}[t]
            \setlength{\figW}{\ChannelFigWidth}
            \setlength{\figH}{\ChannelFigHeight}
            \floatconts{fig:ContChnlVia}
            {\caption{Robust authority of a control channel: the channel is usable while $\Mlo{\bmc{G}_\ell} h$ and $\Mhi{\bmc{G}_\ell} h$ lie on the same side of zero, and adversarial otherwise.}}
            {\ChannelFigFont\begin{tikzpicture}[
        x=\figW/10,
        y=\figH/6.3,
        >=Stealth,
        thick,
      ]

    \def\upperpts{
      (0,2.75) (0.93,2.35) (2.27,1.81) (3.16,2.08) (4.13,2.41)
      (5.24,2.32) (6.13,1.42) (7.25,0) (8.00,-0.73) (8.96,-1.04) (10,-1.10)}
    \def\upperptsrev{
      (10,-1.10) (8.96,-1.04) (8.00,-0.73) (7.25,0) (6.13,1.42) (5.24,2.32)
      (4.13,2.41) (3.16,2.08) (2.27,1.81) (0.93,2.35) (0,2.75)}

    \def\midpts{
      (0,1.36) (1.04,1.72) (2.27,1.05) (3.16,1.27) (4.13,1.46)
      (5.24,1.23) (6.13,0.50) (6.88,-0.19) (7.62,-0.92) (8.74,-1.35) (10,-1.46)}

    \def\lowerpts{
      (0,0.92) (0.78,1.15) (1.67,0) (2.79,-0.42) (3.61,-0.46) (4.42,0)
      (5.13,0.36) (5.76,0) (6.51,-0.73) (7.25,-1.27) (8.36,-2.27)
      (9.11,-2.65) (10,-2.73)}

    \def\tone{1.67}     %
    \def\ttwo{4.42}     %
    \def\tthree{5.76}   %
    \def\tfour{7.25}    %

    \def\ybot{-3.0}
    \def\ytop{3.3}

    \fill[green!15] (0,\ybot)      rectangle (\tone,\ytop);
    \fill[red!12]   (\tone,\ybot)  rectangle (\ttwo,\ytop);
    \fill[green!15] (\ttwo,\ybot)  rectangle (\tthree,\ytop);
    \fill[red!12]   (\tthree,\ybot) rectangle (\tfour,\ytop);
    \fill[green!15] (\tfour,\ybot) rectangle (10,\ytop);

    \fill[black!8]
      plot[hobby] coordinates {\lowerpts}
      -- plot[hobby] coordinates {\upperptsrev}
      -- cycle;

    \foreach \t in {\tone,\ttwo,\tthree,\tfour} {
      \draw[gray,dashed,semithick] (\t,\ybot) -- (\t,\ytop);
    }

    \draw[->] (0,0) -- (10.1,0) node[below right=0cm] {Time};
    \draw[->] (0,\ybot) -- (0,\ytop+0.1);
    \node[rotate=90] at (-0.25,0.15) {Lie Derivative Through $u_\ell$};

    \draw[line width=0.5mm, black!60] plot[hobby] coordinates {\upperpts};
    \draw[line width=0.5mm, black!60] plot[hobby] coordinates {\lowerpts};
    \draw[line width=0.5mm, blue!75!cyan] plot[hobby] coordinates {\midpts};

    \node at (3.35,2.80)  {$\overline{\mathcal{M}}_{\boldsymbol{\mathcal{G}}_\ell}h$};
    \node at (3.80,1.00)  {$\mathcal{L}_{\mathbf{g}_\ell}h$};
    \node at (2.55,-0.95) {$\underline{\mathcal{M}}_{\boldsymbol{\mathcal{G}}_\ell}h$};

    \node[green!45!black] at ({0.5*\tone},-2.25)        {Usable};
    \node[red!70!black]   at ({0.5*(\tone+\ttwo)},-2.25) {Adversarial};

\end{tikzpicture}}
        \end{figure}

        \begin{definition}[Differential-Inclusion-Robust CBF]\label{def:dircbf}
            Given interval-valued maps $(\bmc{F}, \bmc{G})$, an extended class-$\mathcal{K}_\infty$ function $\alpha$, and $\mathcal{D} \subseteq \mathbb{R}^n$, $h$ is a \emph{DIR-CBF} for $(\bmc{F}, \bmc{G})$ on $\mathcal{D}$ with $\alpha$ if
            \begin{align}
                \sup_{\mathbf{u} \in \mathbb{R}^m} \min_{\substack{\mathbf{f} \in \bmc{F}(\mathbf{x})\\ \mathbf{G} \in \bmc{G}(\mathbf{x})}} \psi(\mathbf{x}, \mathbf{u}, \mathbf{f}, \mathbf{G}) > 0 \qquad \forall \mathbf{x} \in \mathcal{D},
            \end{align}
            or, equivalently, if at every $\mathbf{x} \in \mathcal{D}$, some channel is usable or $b(\mathbf{x}) > 0$. In particular, $P(\mathbf{x}) \neq \varnothing$ on $\mathcal{D}$.
        \end{definition}

        With known dynamics, channel $\ell$ loses authority, i.e., becomes adversarial, along a trajectory only at the generically isolated instants at which $\mathcal{L}_{\mathbf{g}_\ell} h$ vanishes. Under uncertainty, it is adversarial over time intervals around these instants (Fig.~\ref{fig:ContChnlVia}), and wherever the inclusion is too wide for the interval of $\mathcal{L}_{\mathbf{g}_\ell} h$ to exclude zero, e.g., far from the data. By Definition~\ref{def:dircbf}, a single-input system therefore needs $b > 0$ wherever its channel is adversarial, whereas a multi-input system may instead rely on another usable channel, since the columns of $\bmc{G}$ contribute additively to \eqref{eq:OtF-CBF_IC}. Finally, as \eqref{eq:worstcase-endpoints} shows, \eqref{eq:OtF-CBF_IC}--\eqref{eq:Padm} depend only on $b$ and the endpoints of the channel intervals, and their derivation uses only that the extrema in \eqref{eq:worstcase} are attained. These, and the results of this subsection, therefore hold as stated for any compact $\bmc{F}(\mathbf{x})$ and compact column enclosures $\bmc{G}(\mathbf{x}) = \bmc{G}_1(\mathbf{x}) \times \cdots \times \bmc{G}_m(\mathbf{x})$, e.g., zonotopes, ellipsoids or mixed-monotone bounds \citep{pati2025rcbf}, with only the computation of the endpoints changing. A coupled enclosure of $\mathbf{G}$ can also be handled by outer-approximating it with the product of its column projections, at the cost of conservatism.

        We say that $(\bmc{F}, \bmc{G})$ is \emph{valid} on $\mathcal{D}$ if $\mathbf{f}(\mathbf{x}) \in \bmc{F}(\mathbf{x})$ and $\mathbf{G}(\mathbf{x}) \in \bmc{G}(\mathbf{x})$ for all $\mathbf{x} \in \mathcal{D}$. As with CBFs, it suffices to impose the barrier condition, and validity, on an open neighborhood of $\mathcal{C}$, and $h$ need be $C^1$ only there.

        \begin{theorem}\label{thm:dircbf-inv}
            Let $\mathcal{O} \supseteq \mathcal{C}$ be open.
            \begin{enumerate}
                \renewcommand{\labelenumi}{(\roman{enumi})}%
                \renewcommand{\theenumi}{\roman{enumi}}%
                \item Let $\mathbf{x} : [0, T) \to \mathbb{R}^n$, $T \in (0, \infty]$, be a Carath\'eodory solution of \eqref{eq:system} under a locally essentially bounded input $\mathbf{u}(\cdot)$, with $\mathbf{x}(0) \in \mathcal{C}$. If $(\bmc{F}, \bmc{G})$ is valid on $\mathbf{x}([0, T)) \cap \mathcal{O}$ and $\mathbf{u}(t) \in P(\mathbf{x}(t))$ for a.e.\ $t$ with $\mathbf{x}(t) \in \mathcal{O}$, then $\mathbf{x}(t) \in \mathcal{C}$ for all $t \in [0, T)$.
                \item Let $(\bmc{F}, \bmc{G})$ be valid on $\mathcal{O}$, with the worst-case Lie derivatives \eqref{eq:worstcase} continuous there, and let $h$ be a DIR-CBF for $(\bmc{F}, \bmc{G})$ on $\mathcal{O}$ with $\alpha$. Then there exists a locally Lipschitz $\boldsymbol{\pi} : \mathcal{O} \to \mathbb{R}^m$ with $\boldsymbol{\pi}(\mathbf{x}) \in P(\mathbf{x})$ on $\mathcal{O}$. Any such $\boldsymbol{\pi}$ renders $\mathcal{C}$ forward invariant, and, if $\mathcal{C}$ is compact, every closed-loop solution with $\mathbf{x}(0) \in \mathcal{C}$ is forward complete.
            \end{enumerate}
        \end{theorem}

        \begin{proofsketch}
            Validity along the solution and $\mathbf{u} \in P$ give $\dot{h} \geq -\alpha(h)$ a.e.\ while the solution stays in $\mathcal{O}$, and a first-crossing argument on the absolutely continuous $h(\mathbf{x}(t))$, which needs no Lipschitz continuity of $\alpha$, rules out $h < 0$. The feedback in (ii) is assembled from locally admissible constant inputs by a partition of unity, using the strict inequality of Definition~\ref{def:dircbf} and convexity of $P(\mathbf{x})$.
        \end{proofsketch}

        Being stated for an input \emph{signal}, (i) also applies, on each interval between updates, to controllers recomputed as the inclusion is refined, for which the following monotonicity property, a consequence of minimizing over smaller sets, is key. The continuity required in (ii) holds, by \eqref{eq:worstcase}, whenever the endpoints of $(\bmc{F}, \bmc{G})$ are continuous.

        \begin{lemma}[Monotone Persistence]\label{lem:persist}
            Let $\bmc{F}'(\mathbf{x}) \subseteq \bmc{F}(\mathbf{x})$ and $\bmc{G}'(\mathbf{x}) \subseteq \bmc{G}(\mathbf{x})$ on $\mathcal{D}$. If $h$ is a DIR-CBF for $(\bmc{F}, \bmc{G})$ on $\mathcal{D}$ with $\alpha$, then it is also a DIR-CBF for $(\bmc{F}', \bmc{G}')$ on $\mathcal{D}$ with the same $\alpha$, and $P(\mathbf{x}) \subseteq P'(\mathbf{x})$ on $\mathcal{D}$.
        \end{lemma}

        \begin{proofhere}
        The term $\alpha(h)$ of $b$ is common to both pairs. Minimizing over a smaller set can only increase the value, so $\Mlo{\bmc{F}'} h \geq \Mlo{\bmc{F}} h$ and $b' \geq b$ on $\mathcal{D}$, and likewise $[\Mlo{\bmc{G}'_\ell} h, \Mhi{\bmc{G}'_\ell} h] \subseteq [\Mlo{\bmc{G}_\ell} h, \Mhi{\bmc{G}_\ell} h]$, so an interval excluding zero still excludes it and a usable channel remains usable. Either condition of Definition~\ref{def:dircbf} under $(\bmc{F}, \bmc{G})$ therefore implies the same condition under $(\bmc{F}', \bmc{G}')$. Finally, for fixed $\mathbf{u}$, each summand $\min(\Mlo{\bmc{G}_\ell} h\, u_\ell, \Mhi{\bmc{G}_\ell} h\, u_\ell)$ in \eqref{eq:worstcase-endpoints} does not decrease when its endpoints are replaced by those of the sub-interval $[\Mlo{\bmc{G}'_\ell} h, \Mhi{\bmc{G}'_\ell} h]$. Together with $b' \geq b$, this gives $P(\mathbf{x}) \subseteq P'(\mathbf{x})$.
        \end{proofhere}

        \paragraph{Implementation via a QP.}
        The penalty $\boldsymbol{\rho} |\mathbf{u}| = \|\textup{diag}(\boldsymbol{\rho})\, \mathbf{u}\|_1$ is the polyhedral counterpart of the Euclidean norms contributed by norm-bounded or Gaussian-process input uncertainty, which lead to second-order cone programs in the related literature \citep{taylor2021towards, castaneda2021pointwise, buch2022sector, aali2024gphocbf, das2025robust}. Here, an epigraph variable $\mathbf{s} \in \mathbb{R}^m$ for $|\mathbf{u}|$ gives the safety filter
        \begin{equation}\label{eq:qp}
            \min_{\mathbf{u}, \mathbf{s} \in \mathbb{R}^m} \ \tfrac{1}{2} \|\mathbf{u} - \mathbf{u}_n(\mathbf{x})\|_\mathbf{H}^2
            \quad \textup{s.t.} \quad
            b(\mathbf{x}) + \boldsymbol{\gamma}(\mathbf{x})\, \mathbf{u} - \boldsymbol{\rho}(\mathbf{x})\, \mathbf{s} \geq 0, \quad -\mathbf{s} \leq \mathbf{u} \leq \mathbf{s},
        \end{equation}
        with $\mathbf{H} \succ 0$ and nominal controller $\mathbf{u}_n = [u_{n,\ell}]$. Since $\boldsymbol{\rho} \geq \mathbf{0}$, $\mathbf{s}$ can always be decreased to $|\mathbf{u}|$, so \eqref{eq:qp} is a convex QP whose $\mathbf{u}$-component is the unique $\mathbf{H}$-weighted projection of $\mathbf{u}_n(\mathbf{x})$ onto $P(\mathbf{x})$, and it is feasible if and only if $P(\mathbf{x}) \neq \varnothing$, which Definition~\ref{def:dircbf} ensures. For a diagonal weight, it can moreover be solved explicitly.

        \begin{proposition}[Explicit Filter]\label{prop:explicit}
            Let $\mathbf{H} = \textup{diag}(\eta_1, \dots, \eta_m) \succ 0$, fix $\mathbf{x}$ at which the condition of Definition~\ref{def:dircbf} holds, and omit the argument $\mathbf{x}$. For $\lambda \geq 0$, let
            \begin{equation}\label{eq:explicit}
                u_\ell(\lambda) \triangleq \mathsf{S}_{\lambda \rho_\ell / \eta_\ell} \big( u_{n,\ell} + \lambda \gamma_\ell / \eta_\ell \big), \qquad \ell = 1, \dots, m,
            \end{equation}
            where $\mathsf{S}_\varepsilon(v) \triangleq \textup{sgn}(v)\, (|v| - \varepsilon)_+$ denotes the soft-thresholding operator, and $\varphi(\lambda) \triangleq b + \boldsymbol{\gamma}\, \mathbf{u}(\lambda) - \boldsymbol{\rho}\, |\mathbf{u}(\lambda)|$. Then $\varphi$ is continuous, nondecreasing and piecewise affine with at most $2m$ breakpoints, and the $\mathbf{u}$-component of the solution of \eqref{eq:qp} is $\mathbf{u}^\ast = \mathbf{u}(\lambda^\ast)$, where $\lambda^\ast = 0$ if $\varphi(0) \geq 0$, i.e., if $\mathbf{u}_n \in P$, and $\lambda^\ast$ is any root of $\varphi$ otherwise.
        \end{proposition}

        \begin{proofsketch}
            For $\lambda \geq 0$, the Lagrangian $\tfrac{1}{2}\|\mathbf{u} - \mathbf{u}_n\|_\mathbf{H}^2 - \lambda (b + \boldsymbol{\gamma}\, \mathbf{u} - \boldsymbol{\rho}\, |\mathbf{u}|)$ is strictly convex and, for diagonal $\mathbf{H}$, separable, and its unique minimizer is the soft-thresholding \eqref{eq:explicit}. Each $u_\ell(\cdot)$ is piecewise affine, with breakpoints only where $|u_{n,\ell} + \lambda \gamma_\ell / \eta_\ell|$ crosses the threshold $\lambda \rho_\ell / \eta_\ell$, and comparing the optimality of $\mathbf{u}(\lambda_1)$ and $\mathbf{u}(\lambda_2)$ shows that $\varphi$ is nondecreasing. If $\varphi(0) < 0$, an input with $b + \boldsymbol{\gamma}\, \mathbf{u} - \boldsymbol{\rho}\, |\mathbf{u}| > 0$, which Definition~\ref{def:dircbf} provides, makes $\varphi$ positive for large $\lambda$, so a root exists, and at $\lambda^\ast$ the Lagrangian bounds the cost of every $\mathbf{u} \in P$ from below by that of $\mathbf{u}(\lambda^\ast) \in P$.
        \end{proofsketch}

        Each component of \eqref{eq:explicit} takes a step along the midpoint $\gamma_\ell$, as the CBF-QP solution $\mathbf{u}_n + \lambda \mathbf{H}^{-1} (\mathcal{L}_{\mathbf{G}} h)^\top$ \citep{ames2017cbfqp} does along $\mathcal{L}_{\mathbf{g}_\ell} h$, and then shrinks the result toward zero by an amount proportional to the radius $\rho_\ell$. In a usable channel whose nominal input has the sign of $\gamma_\ell$, the component thus has the form of the CBF-QP solution, with $\mathcal{L}_{\mathbf{g}_\ell} h$ replaced by the endpoint of its interval closest to zero, i.e., its worst-case value. In an adversarial channel, the threshold grows at least as fast as the step, so $u^\ast_\ell$ lies between $0$ and $u_{n,\ell}$. The filter thus does not use a channel whose effect on $h$ has unknown sign to enforce the barrier condition, and only shrinks its nominal input toward zero as far as that condition requires. Sorting the at most $2m$ breakpoints of $\varphi$ and interpolating linearly on the segment where $\varphi$ changes sign yields $\lambda^\ast$ exactly, at a cost of $O(m \log m)$, that of sorting the breakpoints. Starting from $\varphi(0)$ and its slope, both computed in $O(m)$, a sweep through the sorted breakpoints updates $\varphi$ and its slope in $O(1)$ per breakpoint, since each breakpoint belongs to a single channel and changes only the slope of that channel's contribution. The sweep stops on the first segment on which $\varphi$ reaches zero, or on the final affine piece if there is none, so it costs $O(m)$ after the sort.

    \subsection{Learning the Dynamics On the Fly}\label{subsec:learning}
        \begin{sloppypar}
        We construct the inclusion with the over-approximation algorithm of \citet{djeumou2021onthefly}, which we call $\mathsf{OverApprox}$ and describe in Algorithm~\ref{algo:approx} for general data rather than derivative measurements. It uses constants $L_{f_k}$, $L_{g_{k\ell}}$, said to be valid on a set $\mathcal{A} \subseteq \mathbb{R}^n$ if they upper-bound the Lipschitz constants of $f_k$, $g_{k\ell}$ on $\mathcal{A}$, and prior boxes $\Rf \in \mathbb{IR}^n$ and $\RG \in \mathbb{IR}^{n \times m}$, likewise valid on $\mathcal{A}$ if $\mathbf{f}(\mathbf{x}) \in \Rf$ and $\mathbf{G}(\mathbf{x}) \in \RG$ for all $\mathbf{x} \in \mathcal{A}$. If $\mathcal{A}$ is compact, valid constants exist, as do the uninformative prior boxes $[-M, M]^n$ and $[-M, M]^{n \times m}$ for any $M > \max_{\mathbf{x} \in \mathcal{A}} \max_{k,\ell} \{ |f_k(\mathbf{x})|, |g_{k\ell}(\mathbf{x})| \}$; we assume such constants and boxes are known, and tighter boxes, when available, act as \emph{side information}.
        \end{sloppypar}

        \begin{sloppypar}
        Let $0 = t_0 < t_1 < \cdots$, with $t_i \to \infty$, be the instants at which the inclusion is updated. The dataset available at $t_i$ is $\Tcal_i \triangleq \{ (\mathbf{x}^j, \mathbf{z}^j, \mathbf{u}^j, \bar{\mathbf{D}}^j) \}_{j=0}^{i} \subset \mathbb{R}^n \times \mathbb{R}^n \times \mathbb{R}^m \times \mathbb{R}^n_{\geq 0}$, where the data in $\Tcal_0$ may be collected before $t_0$. We call a datum \emph{consistent} if $\mathbf{x}^j \in \mathcal{A}$ and $\mathbf{f}(\mathbf{x}^j) + \mathbf{G}(\mathbf{x}^j)\mathbf{u}^j \in \mathcal{Z}^j \triangleq \mathbf{z}^j + [-\bar{\mathbf{D}}^j, \bar{\mathbf{D}}^j]$ componentwise. In \citet{djeumou2023onthefly}, $\mathbf{x}^j = \mathbf{x}(s_j)$ and $\mathbf{u}^j = \mathbf{u}(s_j)$ at some $s_j \leq t_j$, and $\mathbf{z}^j$ is a measurement of $\dot{\mathbf{x}}(s_j)$ with $|\mathbf{z}^j - \dot{\mathbf{x}}(s_j)| \leq \bar{\mathbf{D}}$ for a fixed $\bar{\mathbf{D}}$, which gives a consistent datum whenever $\mathbf{x}(s_j) \in \mathcal{A}$. We instead construct consistent data without derivative measurements (Lemma~\ref{lem:integral}). The $\mathsf{OverApprox}$ algorithm maintains a set $\Ecal$ of triples $(\mathbf{x}^j, C^j_\mathcal{F}, C^j_\mathcal{G})$ of interval enclosures of $\mathbf{f}(\mathbf{x}^j)$ and $\mathbf{G}(\mathbf{x}^j)$, extended to arbitrary $\mathbf{x}$ by Lipschitz inflation and intersected with the prior boxes,
        \begin{equation}\label{eq:FG}
            \begin{aligned}
                \Fbold_k(\mathbf{x}, \Ecal) &\triangleq \Rf_k \cap \textstyle\bigcap_{(\mathbf{x}^j, C^j_\mathcal{F}, \cdot) \in \Ecal} \big( C^j_{\mathcal{F}_k} + L_{f_k} \|\mathbf{x} - \mathbf{x}^j\| [-1, 1] \big),\\
                \Gbold_{k\ell}(\mathbf{x}, \Ecal) &\triangleq \RG_{k\ell} \cap \textstyle\bigcap_{(\mathbf{x}^j, \cdot, C^j_\mathcal{G}) \in \Ecal} \big( C^j_{\mathcal{G}_{k\ell}} + L_{g_{k\ell}} \|\mathbf{x} - \mathbf{x}^j\| [-1, 1] \big).
            \end{aligned}
        \end{equation}
        Each datum contracts the enclosures by propagating $\mathbf{f}(\mathbf{x}^j) + \mathbf{G}(\mathbf{x}^j)\mathbf{u}^j \in \mathcal{Z}^j$ through interval arithmetic; a first pass processes the data in order, and subsequent sweeps re-contract every datum against the current enclosures until a fixed point is reached (Algorithm~\ref{algo:approx}). Algorithm~\ref{algo:approx} differs from Algorithm~1 of \citet{djeumou2021onthefly} in three respects: the data provide the intervals $\mathcal{Z}^j$ instead of exact derivatives, the prior boxes are intersected in \eqref{eq:FG} instead of being attached to an auxiliary data point, and each sweep contracts all data against the same set of triples before replacing it.

        \begin{algorithm2e}[t]
            \caption{$\mathsf{OverApprox}(\Tcal_i)$}\label{algo:approx}
            \DontPrintSemicolon
            \KwIn{$\Tcal_i = \{(\mathbf{x}^\iota, \mathbf{z}^\iota, \mathbf{u}^\iota, \bar{\mathbf{D}}^\iota)\}_{\iota=0}^{i}$; Lipschitz constants $L_{f_k}$, $L_{g_{k\ell}}$ and prior boxes $\Rf$, $\RG$ on $\mathcal{A}$.}
            \KwOut{$\Ecal_i = \{(\mathbf{x}^\iota, C^\iota_\mathcal{F}, C^\iota_\mathcal{G})\}_{\iota=0}^{i}$ with $\mathbf{f}(\mathbf{x}^\iota) \in C^\iota_\mathcal{F}$, $\mathbf{G}(\mathbf{x}^\iota) \in C^\iota_\mathcal{G}$.}
            $C^0_\mathcal{F} \gets \Rf$, \ $C^0_\mathcal{G} \gets \RG$, \ $\Ecal_0 \gets \{(\mathbf{x}^0, C^0_\mathcal{F}, C^0_\mathcal{G})\}$\;
            \For(\tcp*[f]{first pass}){$\iota = 1, \dots, i$}{
                $\mathcal{F}^\iota \gets \Fbold(\mathbf{x}^\iota, \Ecal_{\iota-1})$, \ $\mathcal{G}^\iota \gets \Gbold(\mathbf{x}^\iota, \Ecal_{\iota-1})$\;
                $(C^\iota_\mathcal{F}, C^\iota_\mathcal{G}) \gets \mathsf{UpdateSets}(\mathbf{z}^\iota, \mathbf{u}^\iota, \mathcal{F}^\iota, \mathcal{G}^\iota, \bar{\mathbf{D}}^\iota)$\;
                $\Ecal_\iota \gets \Ecal_{\iota-1} \cup \{(\mathbf{x}^\iota, C^\iota_\mathcal{F}, C^\iota_\mathcal{G})\}$\;
            }
            \Repeat(\tcp*[f]{sweeps}){$\Ecal_i$ is unchanged}{
                \For{$\iota = 0, \dots, i$}{
                    $\mathcal{F}^\iota \gets \Fbold(\mathbf{x}^\iota, \Ecal_i)$, \ $\mathcal{G}^\iota \gets \Gbold(\mathbf{x}^\iota, \Ecal_i)$\;
                    $(\tilde{C}^\iota_\mathcal{F}, \tilde{C}^\iota_\mathcal{G}) \gets \mathsf{UpdateSets}(\mathbf{z}^\iota, \mathbf{u}^\iota, \mathcal{F}^\iota, \mathcal{G}^\iota, \bar{\mathbf{D}}^\iota)$\;
                }
                $\Ecal_i \gets \{(\mathbf{x}^\iota, \tilde{C}^\iota_\mathcal{F}, \tilde{C}^\iota_\mathcal{G})\}_{\iota=0}^{i}$\;
            }
            \Return{$\Ecal_i$}\;
        \end{algorithm2e}

        Algorithm~\ref{algo:approx} indexes the data by $\iota$. With $\mathcal{Z}^\iota$ as above, write $\mathcal{Y}^\iota \triangleq \mathcal{G}^\iota \mathbf{u}^\iota \in \mathbb{IR}^n$. For $k \in \{1, \dots, n\}$ and $\ell \in \{1, \dots, m\}$, let $\mathcal{Q}^\iota_{k,\ell} \triangleq \sum_{p > \ell} \mathcal{G}^\iota_{kp} u^\iota_p$; then $\mathsf{UpdateSets}(\mathbf{z}^\iota, \mathbf{u}^\iota, \mathcal{F}^\iota, \mathcal{G}^\iota, \bar{\mathbf{D}}^\iota)$ returns $C^\iota_\mathcal{F} = [C^\iota_{\mathcal{F}_k}]$ and $C^\iota_\mathcal{G} = [C^\iota_{\mathcal{G}_{k\ell}}]$ given by
        \begin{subequations}\label{eq:contraction-fG}
        \begin{align}
            C^\iota_{\mathcal{F}_k} &\triangleq \mathcal{F}^\iota_k \cap \big( \mathcal{Z}^\iota_k - \mathcal{Y}^\iota_k \big), \qquad
            \mathcal{S}_{k,0} \triangleq \big( \mathcal{Z}^\iota_k - C^\iota_{\mathcal{F}_k} \big) \cap \mathcal{Y}^\iota_k, \\
            C^\iota_{\mathcal{G}_{k\ell}} &\triangleq \begin{cases}
                \Big( \big( \mathcal{S}_{k,\ell-1} - \mathcal{Q}^\iota_{k,\ell} \big) \cap \mathcal{G}^\iota_{k\ell} u^\iota_\ell \Big) \dfrac{1}{u^\iota_\ell}, & u^\iota_\ell \neq 0, \\
                \mathcal{G}^\iota_{k\ell}, & \textup{otherwise},
            \end{cases} \\
            \mathcal{S}_{k,\ell} &\triangleq \big( \mathcal{S}_{k,\ell-1} - C^\iota_{\mathcal{G}_{k\ell}} u^\iota_\ell \big) \cap \mathcal{Q}^\iota_{k,\ell}.
        \end{align}
        \end{subequations}
        If $\mathbf{f}(\mathbf{x}^\iota) \in \mathcal{F}^\iota$, $\mathbf{G}(\mathbf{x}^\iota) \in \mathcal{G}^\iota$, and $\mathbf{f}(\mathbf{x}^\iota) + \mathbf{G}(\mathbf{x}^\iota)\mathbf{u}^\iota \in \mathcal{Z}^\iota$, then $\mathbf{f}(\mathbf{x}^\iota) = [\mathbf{f}(\mathbf{x}^\iota) + \mathbf{G}(\mathbf{x}^\iota)\mathbf{u}^\iota] - \mathbf{G}(\mathbf{x}^\iota)\mathbf{u}^\iota \in \mathcal{F}^\iota \cap (\mathcal{Z}^\iota - \mathcal{Y}^\iota) = C^\iota_\mathcal{F}$, and the same reasoning applies to $\mathcal{S}_{k,\ell}$ and $C^\iota_\mathcal{G}$; this is the mechanism behind Theorem~\ref{thm:valid}. Moreover, $C^\iota_\mathcal{F} \subseteq \mathcal{F}^\iota$ and $C^\iota_\mathcal{G} \subseteq \mathcal{G}^\iota$. We denote by $(\mathsf{F}^i, \mathsf{G}^i)$ the inclusion available at $t_i$, with $\mathsf{F}^i(\mathbf{x}) \triangleq \Fbold(\mathbf{x}, \Ecal_i)$ and $\mathsf{G}^i(\mathbf{x}) \triangleq \Gbold(\mathbf{x}, \Ecal_i)$, where $\Ecal_i = \mathsf{OverApprox}(\Tcal_i)$, and by $P^i$ its robust admissible set \eqref{eq:Padm}.
        \end{sloppypar}

        \begin{theorem}[Adapted from {\citealp[Theorem~1]{djeumou2021onthefly}}]\label{thm:valid}
            Let $L_{f_k}$, $L_{g_{k\ell}}$ be valid Lipschitz constants and $(\Rf, \RG)$ valid prior boxes on $\mathcal{A}$, and let every datum of $\Tcal_i$ be consistent. Then $(\mathsf{F}^i, \mathsf{G}^i)$ is valid on $\mathcal{A}$.
        \end{theorem}

        The original statement assumes derivative measurements, but the algorithm uses the data only through $\mathbf{u}^j$ and the enclosure property of $\mathcal{Z}^j$, as the mechanism above shows, so consistency suffices.

        \paragraph{Derivative-free data.}
        Recomputing the feedback at an update instant $t_i$ makes $\mathbf{u}$, and hence $\dot{\mathbf{x}}$, discontinuous, so the signal regularity required by robust differentiators fails, as does the bound on $\ddot{\mathbf{x}}$ assumed for finite differences \citep{pati2025rcbf}. Integral relations avoid derivatives altogether, but hold exactly only for linearly parameterized models, whose constant parameters factor out of the integral \citep{isaly2021adaptive, cohen2022duality}. We use an integral relation for general $\mathbf{f}$ and $\mathbf{G}$ instead, and bound its error using only the Lipschitz constants that Theorem~\ref{thm:valid} already assumes, so that no regularity of the measured signal is needed. This extends a finite-difference bound of \citet[Lemma~4(ii)]{ornik2020learning} from inputs held constant over the differencing window to inputs that vary within it.

        \begin{lemma}[Integral Data]\label{lem:integral}
            Let $L_{f_k}$, $L_{g_{k\ell}}$ be valid Lipschitz constants on $\mathcal{A}$, let $\mathbf{u}(\cdot)$ be locally essentially bounded, and let $\mathbf{x}$ be a solution of \eqref{eq:system} on an interval containing a window $W = [a, a + \tau]$ of length $\tau > 0$, with $\mathbf{x}(W) \subseteq \mathcal{A}$. For an anchor time $s^\ast \in W$, the datum $(\mathbf{x}^\ast, \mathbf{z}, \bar{\mathbf{u}}, \bar{\mathbf{D}})$ with $\bar{\mathbf{D}} \triangleq [\bar{D}_k]$ and
            \begin{equation}\label{eq:datum}
            \begin{gathered}
                \mathbf{x}^\ast \triangleq \mathbf{x}(s^\ast), \qquad
                \mathbf{z} \triangleq \frac{\mathbf{x}(a + \tau) - \mathbf{x}(a)}{\tau}, \qquad
                \bar{\mathbf{u}} \triangleq \frac{1}{\tau} \int_W \mathbf{u}(s)\, \textup{d}s, \\
                \bar{D}_k \triangleq \frac{1}{\tau} \int_W \Big( L_{f_k} + \textstyle\sum_{\ell = 1}^m L_{g_{k\ell}} |u_\ell(s)| \Big) \|\mathbf{x}(s) - \mathbf{x}^\ast\|\, \textup{d}s,
            \end{gathered}
            \end{equation}
            is consistent.
        \end{lemma}

        \begin{proofhere}
        The solution $\mathbf{x}$ is absolutely continuous with $\dot{\mathbf{x}} = \mathbf{f}(\mathbf{x}) + \mathbf{G}(\mathbf{x})\mathbf{u}$ a.e., the right-hand side being measurable and essentially bounded on $W$, so $\tau \mathbf{z} = \int_W [\mathbf{f}(\mathbf{x}(s)) + \mathbf{G}(\mathbf{x}(s))\mathbf{u}(s)]\, \textup{d}s$. Subtracting $\tau[\mathbf{f}(\mathbf{x}^\ast) + \mathbf{G}(\mathbf{x}^\ast)\bar{\mathbf{u}}] = \int_W [\mathbf{f}(\mathbf{x}^\ast) + \mathbf{G}(\mathbf{x}^\ast)\mathbf{u}(s)]\, \textup{d}s$,
            \begin{equation*}
                \tau \big( \mathbf{z} - \mathbf{f}(\mathbf{x}^\ast) - \mathbf{G}(\mathbf{x}^\ast)\bar{\mathbf{u}} \big) = \int_W \Big( \big[ \mathbf{f}(\mathbf{x}(s)) - \mathbf{f}(\mathbf{x}^\ast) \big] + \big[ \mathbf{G}(\mathbf{x}(s)) - \mathbf{G}(\mathbf{x}^\ast) \big] \mathbf{u}(s) \Big)\, \textup{d}s.
            \end{equation*}
            Since $\mathbf{x}(s), \mathbf{x}^\ast \in \mathcal{A}$, the $k$-th component of the integrand is bounded by the integrand of $\bar{D}_k$ in \eqref{eq:datum}, so $|z_k - f_k(\mathbf{x}^\ast) - [\mathbf{G}(\mathbf{x}^\ast)\bar{\mathbf{u}}]_k| \leq \bar{D}_k$ for each $k$. As $\mathbf{x}^\ast \in \mathcal{A}$, the datum is consistent.
        \end{proofhere}

        A bound on $\|\dot{\mathbf{x}}\|$ gives an a~priori estimate of $\bar{\mathbf{D}}$. Let $c_k(s) \triangleq L_{f_k} + \sum_{\ell=1}^m L_{g_{k\ell}} |u_\ell(s)|$ denote the weight in the integrand of $\bar{D}_k$, and suppose that $\|\dot{\mathbf{x}}\| \leq V$ and $c_k \leq \bar{c}_k$ on $W$. The former gives $\|\mathbf{x}(s) - \mathbf{x}^\ast\| \leq V |s - s^\ast|$, and hence $\bar{D}_k \leq \bar{c}_k V \tau / 2$ for the anchor $s^\ast = a + \tau$ and $\bar{D}_k \leq \bar{c}_k V \tau / 4$ for the midpoint anchor $s^\ast = a + \tau/2$. The estimate thus scales linearly with $\tau$, so that, unlike with derivative measurements, the accuracy of the data is set by the choice of $\tau$, and, unlike a bound on $|\ddot{x}_k|$, it does not involve $\dot{\mathbf{u}}$. For an input constant on $W$, $c_k$ is constant, and the first bound is the finite-difference bound of \citet[Lemma~4(ii)]{ornik2020learning}, up to the choice of norm. Lemma~\ref{lem:integral}, however, evaluates $\bar{\mathbf{D}}$ on the measured trajectory, so it needs no bound on $\|\dot{\mathbf{x}}\|$, and the $\bar{\mathbf{D}}$ it yields never exceeds these estimates. Online, datum $j$ is formed from a window $W$ ending no later than $t_j$; the input may be discontinuous within it, and no bound on $\ddot{\mathbf{x}}$ or $\dot{\mathbf{u}}$ is involved. Since the state is measured and $\mathcal{A}$ is known, $\mathbf{x}(W) \subseteq \mathcal{A}$ can be checked online and windows that leave $\mathcal{A}$ discarded, so the conclusion of Theorem~\ref{thm:valid} holds wherever the trajectory goes.

    \subsection{On-the-Fly Safety}\label{subsec:otf}
        In closed loop, the inclusion is updated at every $t_i$, and the controller, e.g., the QP filter \eqref{eq:qp}, is set up with $(\mathsf{F}^i, \mathsf{G}^i)$ on $[t_i, t_{i+1})$. Safety under such on-the-fly updates rests on the inclusion only shrinking as data accumulate.

        \begin{lemma}[Pointwise Nestedness]\label{lem:nested}
            The inclusions produced by $\mathsf{OverApprox}$ satisfy, for all $\mathbf{x} \in \mathcal{A}$ and $i \in \bar{\mathbb{N}}$, $\mathsf{F}^{i+1}(\mathbf{x}) \subseteq \mathsf{F}^i(\mathbf{x})$ and $\mathsf{G}^{i+1}(\mathbf{x}) \subseteq \mathsf{G}^i(\mathbf{x})$.
        \end{lemma}

        \begin{proofsketch}
            Interval addition, scaling and intersection are inclusion isotonic \citep{moore1966interval}, so smaller enclosures at the data points give smaller inclusions \eqref{eq:FG} at every $\mathbf{x}$, and $\mathsf{UpdateSets}$ maps smaller input enclosures to smaller outputs. The first passes on $\Tcal_{i+1}$ and $\Tcal_i$ coincide until datum $i+1$, which comes last and only adds terms to \eqref{eq:FG}, and induction over the sweeps, each of which can only shrink the enclosures, shows that each enclosure on $\Tcal_{i+1}$ lies in its counterpart on $\Tcal_i$.
        \end{proofsketch}

        Lemma~\ref{lem:nested} also holds if the sweeps are terminated early, provided $\mathsf{OverApprox}$ performs at least as many sweeps on $\Tcal_{i+1}$ as on $\Tcal_i$ (Appendix~\ref{app:proofs}). Lemma~\ref{lem:persist} then shows that the controller can be updated at every $t_i$ without re-verifying that $h$ is a DIR-CBF.

        \begin{theorem}[On-the-Fly Safety]\label{thm:main_BT}
            Let the hypotheses of Theorem~\ref{thm:valid} hold for every $i \in \bar{\mathbb{N}}$, let $(\mathsf{F}^i, \mathsf{G}^i)$ be the inclusions produced by $\mathsf{OverApprox}$ at $t_i$, let $\mathcal{O}$ be open with $\mathcal{C} \subseteq \mathcal{O} \subseteq \mathcal{A}$, and suppose $h$ is a DIR-CBF for $(\mathsf{F}^0, \mathsf{G}^0)$ on $\mathcal{O}$ with $\alpha$. Then $h$ is a DIR-CBF for every $(\mathsf{F}^i, \mathsf{G}^i)$ on $\mathcal{O}$ with the same $\alpha$, and $\varnothing \neq P^0(\mathbf{x}) \subseteq P^1(\mathbf{x}) \subseteq \cdots$ for all $\mathbf{x} \in \mathcal{O}$. Moreover, there exists a locally Lipschitz $\boldsymbol{\pi}^0 : \mathcal{O} \to \mathbb{R}^m$ with $\boldsymbol{\pi}^0(\mathbf{x}) \in P^0(\mathbf{x})$ on $\mathcal{O}$, and, for any locally Lipschitz $\boldsymbol{\pi}^i : \mathcal{O} \to \mathbb{R}^m$ with $\boldsymbol{\pi}^i(\mathbf{x}) \in P^i(\mathbf{x})$ on $\mathcal{O}$, e.g., $\boldsymbol{\pi}^i = \boldsymbol{\pi}^0$, the on-the-fly feedback
            \begin{equation}\label{eq:otf-feedback}
                \mathbf{u}(t) = \boldsymbol{\pi}^i(\mathbf{x}(t)), \qquad t \in [t_i, t_{i+1}), \quad i \in \bar{\mathbb{N}},
            \end{equation}
            is such that every maximal closed-loop solution $\mathbf{x} : [0, t_{\max}) \to \mathcal{O}$ with $\mathbf{x}(0) \in \mathcal{C}$ satisfies $\mathbf{x}(t) \in \mathcal{C}$ for all $t \in [0, t_{\max})$, and is moreover forward complete if $\mathcal{C}$ is compact.
        \end{theorem}

        \begin{proofsketch}
            Lemma~\ref{lem:nested} and Lemma~\ref{lem:persist} propagate the barrier property and the chain of admissible sets, and Theorem~\ref{thm:dircbf-inv}(ii) guarantees the existence of $\boldsymbol{\pi}^0$. On each $[t_i, t_{i+1})$, Theorem~\ref{thm:dircbf-inv}(i) with $(\mathsf{F}^i, \mathsf{G}^i)$ carries $\mathbf{x}(t_i) \in \mathcal{C}$ to $\mathbf{x}(t_{i+1}) \in \mathcal{C}$, and compactness of $\mathcal{C}$ excludes a finite escape time.
        \end{proofsketch}

        The hypothesis of Theorem~\ref{thm:main_BT} need only be checked once, for the initial inclusion, but it holds only if that inclusion is informative near $\partial\mathcal{C}$. With uninformative prior boxes, no channel is usable, and $b = \alpha(h) - M\|\nabla h\|_1 < 0$ near $\partial\mathcal{C}$ except possibly close to the first data point, so side information is required there, e.g., bounds on $\mathbf{G}$ that fix the sign of some $\mathcal{L}_{\mathbf{g}_\ell} h$, or bounds on $\mathbf{f}$ that exclude drift toward $\partial\mathcal{C}$.

        \begin{remark}[Deferred certificate]\label{rem:deferred}
            Without such side information, Theorem~\ref{thm:main_BT} still yields a deferred certificate, contingent on what the data reveal: if $h$ is a DIR-CBF for $(\mathsf{F}^{i^\ast}, \mathsf{G}^{i^\ast})$ on $\mathcal{O}$ at some update $i^\ast$ and $\mathbf{x}(t_{i^\ast}) \in \mathcal{C}$, its conclusions hold from $t_{i^\ast}$ onward. Before $t_{i^\ast}$, no guarantee can hold uniformly on $\mathcal{O}$, as the available information is then consistent with dynamics that leave $\mathcal{C}$ through parts of $\partial\mathcal{C}$ under any input.
        \end{remark}

        \begin{remark}[Trajectory-wise certificate]\label{rem:trajwise}
            More generally, the DIR-CBF property serves only to ensure that admissible inputs exist; along a given solution, Theorem~\ref{thm:dircbf-inv}(i) requires only validity of $(\mathsf{F}^i, \mathsf{G}^i)$ and $\mathbf{u}(t) \in P^i(\mathbf{x}(t))$ for a.e.\ $t \in [t_i, t_{i+1})$. Hence, if $\mathbf{x}(t_k) \in \mathcal{C}$ for some $k$ and a locally essentially bounded input satisfies this for a.e.\ $t \geq t_k$, as it does whenever the QP \eqref{eq:qp} remains feasible along the solution, then Theorem~\ref{thm:dircbf-inv}(i), applied on each interval between updates, shows that the solution remains in $\mathcal{C}$ from $t_k$ onward, for as long as it remains in $\mathcal{A}$. Feasibility is known each time the QP is solved, so this certificate is available online, requires no condition on $\mathcal{O}$, and remains in effect for as long as the QP stays feasible. Intuitively, the data need only render the QP feasible where the solution passes, in particular where it approaches $\partial\mathcal{C}$, rather than on all of $\mathcal{O}$. It can thus certify a run long before a deferred certificate applies, or when none does.
        \end{remark}

        \begin{remark}[Non-compact sets]\label{rem:noncompact}
            Compactness of $\mathcal{A}$ serves only to ensure that valid Lipschitz constants and $M$ exist, and compactness of $\mathcal{C}$ only to ensure that solutions are forward complete. For globally Lipschitz $(\mathbf{f}, \mathbf{G})$, one may thus take $\mathcal{A} = \mathbb{R}^n$ and any closed $\mathcal{C}$, with invariance on the interval of existence, or for all $t \geq 0$ if the closed-loop solutions can be assumed forward complete; as each datum bounds the drift enclosure whenever $\RG$ is bounded, $\Rf = (-\infty, \infty)^n$ may then be used. Otherwise, an open $\mathcal{O}$ as in Theorem~\ref{thm:main_BT} exists if and only if $\mathcal{C} \subseteq \textup{Int}(\mathcal{A})$. If not, e.g., for unbounded $\mathcal{C}$ and compact $\mathcal{A}$, suppose $h$ is a DIR-CBF for $(\mathsf{F}^0, \mathsf{G}^0)$ on $\mathcal{O} \cap \mathcal{A}$ for some open $\mathcal{O} \supseteq \mathcal{C}$. The argument of Theorem~\ref{thm:main_BT} then shows that every closed-loop solution with $\mathbf{x}(0) \in \mathcal{C} \cap \mathcal{A}$ remains in $\mathcal{C}$ for as long as it remains in $\mathcal{A}$. In practice, it usually suffices to take $\mathcal{A}$ as a bounded workspace and $M$ large enough for it, as in the unicycle example of Section~\ref{sec:sim}.
        \end{remark}

\section{Numerical Simulations}\label{sec:sim}
    We illustrate the results on two vehicles, a fully actuated planar vehicle with misaligned actuation and an underactuated unicycle, both moving in the rigid-body vortex $\mathbf{w}(\mathbf{p}) = \Omega\, [-p_y \;\, p_x + 0.5]^\top$ of angular rate $\Omega = \pi/20$ centered at $\mathbf{p}_v = [-0.5 \;\, 0]^\top$, with $\mathbf{p} = [p_x \;\, p_y]^\top$ the position. In each example, random inputs are first applied on $[0, 2.5)$, with the nominal controller and the safety filters inactive, while the learning algorithm collects data. A nominal controller with access to the exact dynamics then tracks a reference path that leaves the safe set. We compare the unfiltered nominal controller, its filtering by a CBF-QP with the exact dynamics, and its filtering by the DIR-CBF-QP \eqref{eq:qp}, for which $\mathbf{f}$ and $\mathbf{G}$ are unknown and accessible only through the inclusions of Algorithm~\ref{algo:approx}, refined every $t_{i+1} - t_i = 0.1$ from data produced by Lemma~\ref{lem:integral} with $\tau = 0.01$. We call a run DIR-CBF~I if Theorem~\ref{thm:main_BT} certifies it from $t = 0$, and DIR-CBF~II if it relies instead on the trajectory-wise or a deferred certificate (Remarks~\ref{rem:trajwise} and~\ref{rem:deferred}). Further details are given in Appendix~\ref{app:sim}.

    \paragraph{Planar vehicle with misaligned actuation.}
    A holonomic vehicle, commanded in velocity, moves in the flow field $\mathbf{w}$, and its commands are applied in a frame rotated by an unknown, position-dependent misalignment $\phi(\mathbf{p})$ through unknown gains $\kappa_1, \kappa_2 > 0$:
    \begin{equation}\label{eq:planar}
        \dot{\mathbf{p}} = \mathbf{w}(\mathbf{p}) + \underbrace{\begin{bmatrix} \kappa_1 \cos\phi(\mathbf{p}) & -\kappa_2 \sin\phi(\mathbf{p}) \\ \kappa_1 \sin\phi(\mathbf{p}) & \kappa_2 \cos\phi(\mathbf{p}) \end{bmatrix}}_{\mathbf{G}(\mathbf{p})} \mathbf{u},
    \end{equation}
    an instance of \eqref{eq:system} with $n = m = 2$ and $\mathbf{G}$ invertible. In simulation, $\phi(\mathbf{p}) = 0.4 \sin(1.5\, p_x + 0.5)$, $\kappa_1 = 1.1$ and $\kappa_2 = 0.9$, so that the off-diagonal entries of $\mathbf{G}$ change sign across the workspace. The safe set is the unit disk, $h(\mathbf{p}) = 1 - \|\mathbf{p}\|^2$, and we take $\alpha(s) = 2.5\, s$ and $\mathbf{H} = \mathbf{I}$.

    The vehicle starts at $\mathbf{p}(0) = [0 \;\, 0.25]^\top$, and two DIR-CBF filters are compared. For DIR-CBF~I, only the bounds $\kappa_\ell \in [\underline{\kappa}, \bar{\kappa}]$ and $|\phi| \leq \bar{\phi}$ are known, which yields a prior box $\RG$ with diagonal entries $[\underline{\kappa} \cos\bar{\phi}, \bar{\kappa}]$ and off-diagonal entries $[-\bar{\kappa} \sin\bar{\phi}, \bar{\kappa} \sin\bar{\phi}]$, while $\Rf = [-M, M]^2$. A direct computation from \eqref{eq:worstcase} shows that, for these boxes, channel~1 (resp.\ 2) is usable at $\mathbf{x}$ if and only if $|\partial_2 h| < \beta |\partial_1 h|$ (resp.\ $|\partial_1 h| < \beta |\partial_2 h|$), where $\beta \triangleq (\underline{\kappa}/\bar{\kappa}) \cot\bar{\phi}$. Hence, some channel is usable wherever $\nabla h \neq \mathbf{0}$ if and only if $\tan\bar{\phi} < \underline{\kappa}/\bar{\kappa}$. Since $\nabla h$ vanishes only at the origin, where $b = \alpha(1) > 0$, $h$ is then a DIR-CBF on $\mathcal{A}$ for the constant inclusion $(\Rf, \RG)$, hence, by \eqref{eq:FG} and Lemma~\ref{lem:persist}, for $(\mathsf{F}^0, \mathsf{G}^0)$, and Theorem~\ref{thm:main_BT} applies from $t = 0$ without any information on $\mathbf{w}$. In simulation, $\underline{\kappa} = 0.8$, $\bar{\kappa} = 1.2$ and $\bar{\phi} = 0.5$, so that $\tan\bar{\phi} \approx 0.55 < 2/3$. DIR-CBF~II starts instead from uninformative prior boxes, for which no channel is usable and $b < 0$ near $\partial\mathcal{C}$, so it relies on the certificates that need no side information: the trajectory-wise certificate (Remark~\ref{rem:trajwise}), and a deferred one (Remark~\ref{rem:deferred}) once the data cover the vicinity of $\partial\mathcal{C}$.

\begin{figure}[t]
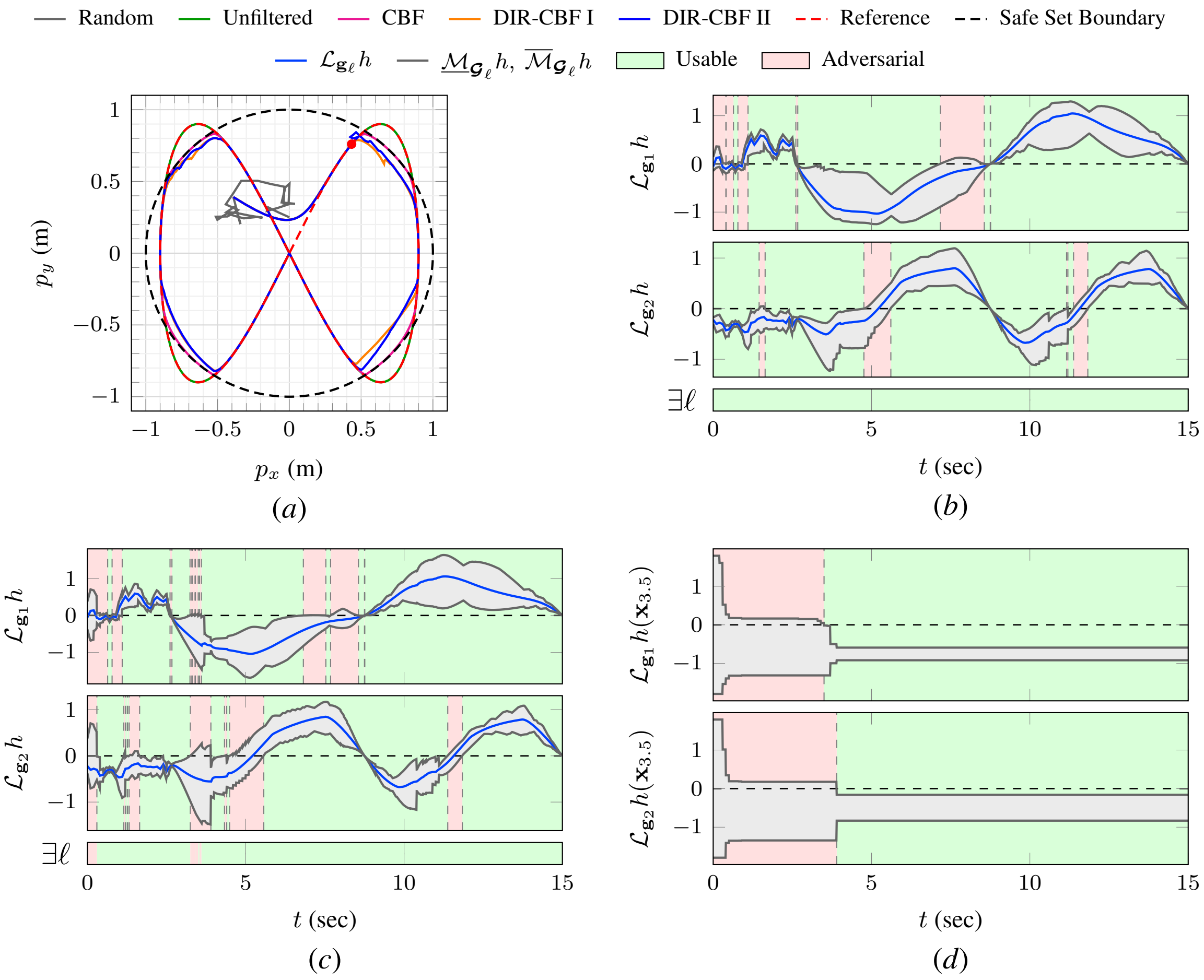

        \floatconts{fig:planar}
        {\caption{Planar vehicle. \subfigurelabel{a} Paths, and the fixed state $\mathbf{x}_{3.5}$ (red dot). \subfigurelabel{b}, \subfigurelabel{c} Interval of $\mathcal{L}_{\mathbf{g}_\ell} h$ (gray) and its true value along the DIR-CBF~I and II runs; dashed lines mark changes of usability, and the bottom bar is green whenever some channel is usable. \subfigurelabel{d} The intervals at $\mathbf{x}_{3.5}$ along the DIR-CBF~II run.}}
        {%
            \SimLegendPlanarPaths\par
            \SimLegendFeas\par\smallskip
            \SimSlot{\subfigure[][t]{\label{fig:planar_path}\SimPathsPlanar[xlim={-1.1}{1.1}, ylim={-1.1}{1.1}]}}\hfill
            \SimSlot{\subfigure[][t]{\label{fig:planar_feas1}\SimFeas{P}{DirI}}}\par\medskip
            \SimSlot{\subfigure[][t]{\label{fig:planar_feas2}\SimFeas{P}{DirII}}}\hfill
            \SimSlot{\subfigure[][t]{\label{fig:planar_fixed}\SimFeas[state=\mathbf{x}_{3.5}]{P}{Fixed}}}%
        }
    \end{figure}

    Without filtering, the vehicle follows the reference out of the safe set (Fig.~\ref{fig:planar_path}). All filtered runs remain in $\mathcal{C}$: the CBF-QP reaches its boundary, whereas both DIR-CBF filters keep a small margin ($\max \|\mathbf{p}\| \approx 0.98$ and $0.99$, respectively), the cost of robustness to the remaining uncertainty. Under DIR-CBF~I, some channel is usable at all times (Fig.~\ref{fig:planar_feas1}), as predicted, the two channels losing authority alternately, around the points where $\mathbf{p} \perp \mathbf{g}_\ell(\mathbf{p})$. Under DIR-CBF~II, the only periods without a usable channel are the initial data collection and a brief interval around $t \approx 3.4$ (Fig.~\ref{fig:planar_feas2}), where $b > 0$. The filter thus remains feasible once activated, which certifies the run trajectory-wise. Fig.~\ref{fig:planar_fixed} shows the intervals at the fixed state $\mathbf{x}_{3.5}$, reached by the CBF-QP run at $t = 3.5$, along the DIR-CBF~II run. They tighten sharply during the initial data collection, change little until $\mathbf{x}(t)$ passes nearby, and then exclude zero, from $t \approx 3.5$ for channel~1 and from $t \approx 3.9$ for channel~2. As guaranteed by Lemma~\ref{lem:nested}, they never widen.

    Fig.~\ref{fig:snapshots} shows, at six instants of the DIR-CBF~II run of the planar vehicle, where the condition of Definition~\ref{def:dircbf} holds for the inclusion $(\mathsf{F}^i, \mathsf{G}^i)$ of the latest update, evaluated on a grid of spacing $0.01$. Initially, only the prior boxes and the first datum are available, so no channel is usable, and $b > 0$ only near the origin, where $\nabla h$ vanishes. By the end of the random-input phase, the certified region covers most of $\mathcal{C}$, and from the update at $t = 5$ on it covers all grid points in $\mathcal{C}$. As the filter is active from $t = 2.5$ on and $\mathbf{x}(5) \in \mathcal{C}$, the deferred certificate (Remark~\ref{rem:deferred}) thus applies from $t = 5$ on, up to the grid resolution. Since the endpoints in \eqref{eq:FG} are continuous, the set on which the condition holds is open, so it then also contains an open set $\mathcal{O}$ with $\mathcal{C} \subseteq \mathcal{O} \subseteq \mathcal{A}$.

    \begin{figure}[t]
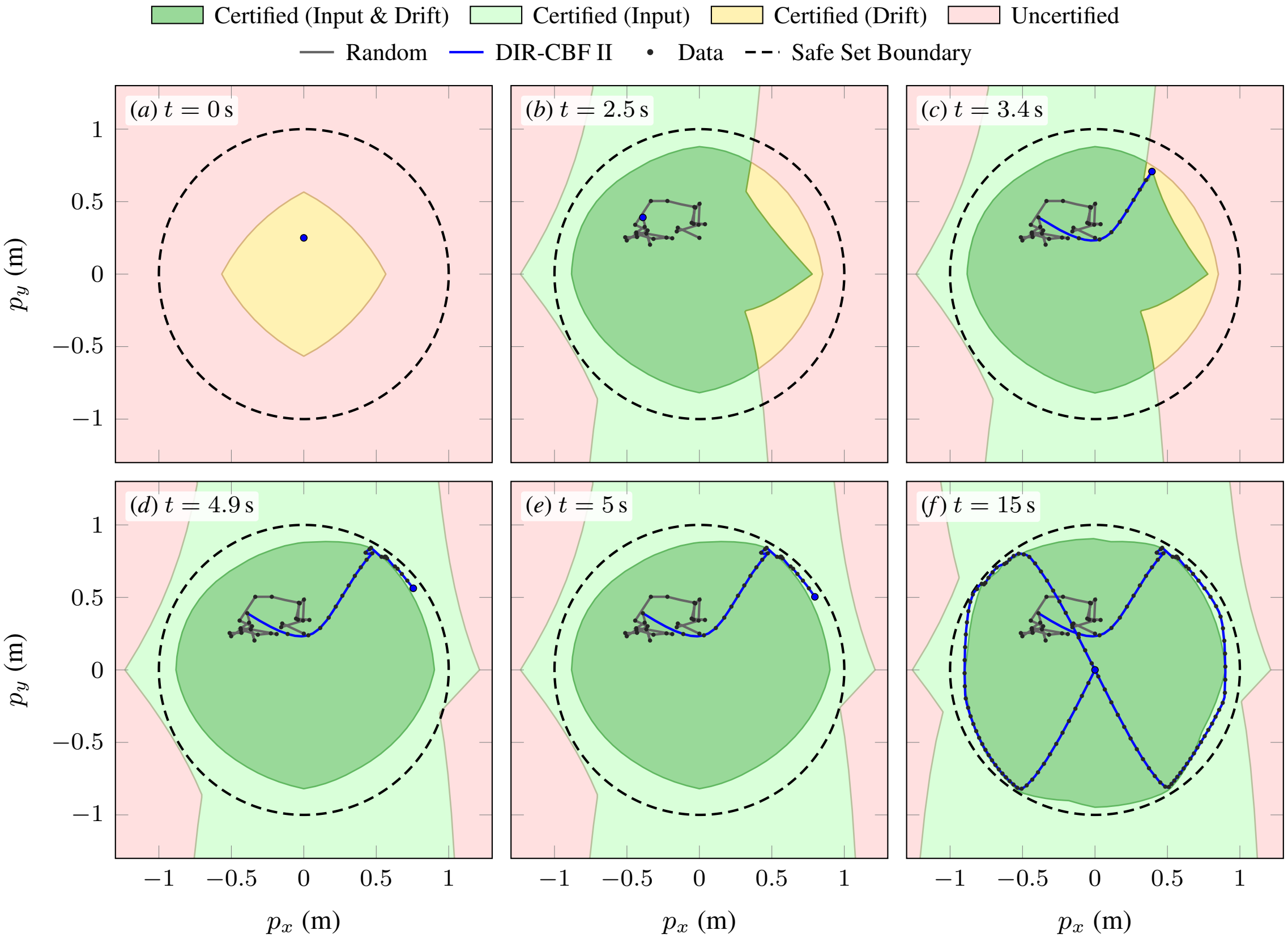

        \floatconts{fig:snapshots}
        {\caption{Certified region along the DIR-CBF~II run of the planar vehicle, for the inclusion of the latest update: the condition of Definition~\ref{def:dircbf} holds through a usable channel and $b > 0$ (dark green), through a usable channel only (light green), through $b > 0$ only (yellow), or not at all (red). Also shown are the path so far, the data points $\mathbf{x}^j$ and the current position. All grid points in $\mathcal{C}$ are certified from \subfigurelabel{e} on.}}
        {%
            \SimLegendSnapshots\par\smallskip
            \SimSnapshots[width=4.4cm] %
        }
    \end{figure}

\begin{figure}[t]
        \floatconts{fig:uni_geom}
        {\caption{Geometry of the safe set of the unicycle for the parameters of Section~\ref{sec:sim}. \subfigurelabel{a} Slice of $\mathcal{C}$ for the heading indicated by the arrow. Where the heading is more than $80^\circ$ from the outward normal, i.e., where $\zeta < c$, the last term of \eqref{eq:uni-cbf} adds an extra clearance (light red). Slices for other headings are rotations of this one. \subfigurelabel{b} The clearance $d - r_o$ on $\partial\mathcal{C}$ against the angle $\arccos\zeta$ between the heading and the outward normal.}}
        {%
            \pgfmathdeclarefunction{UniGeoExtra}{1}{\pgfmathparse{0.1*(max(0,0.173648-cos(#1)))^2}}%
\begin{tikzpicture}[font=\footnotesize]
\begin{axis}[name=uniA, width=0.30\linewidth, height=0.30\linewidth, scale only axis, axis equal image,
    xmin=-0.85, xmax=0.85, ymin=-0.85, ymax=0.85,
    xlabel={$p_x$ (m)}, ylabel={$p_y$ (m)}, tick label style={font=\scriptsize},
    xtick={-0.5,0,0.5}, ytick={-0.5,0,0.5},
    every axis plot/.append style={no markers}]
  \addplot[draw=none, fill=red!12, domain=0:360, samples=361, variable=\t]
    ({(0.5 + UniGeoExtra(\t))*cos(\t)}, {(0.5 + UniGeoExtra(\t))*sin(\t)}) -- cycle;
  \addplot[draw=black!60, fill=black!15, domain=0:360, samples=121, variable=\t]
    ({0.5*cos(\t)}, {0.5*sin(\t)}) -- cycle;
  \addplot[gray, dashed, semithick] coordinates {(0,0) ({0.85*cos(80)},{0.85*sin(80)})};
  \addplot[gray, dashed, semithick] coordinates {(0,0) ({0.85*cos(-80)},{0.85*sin(-80)})};
  \addplot[black, line width=1pt, domain=0:360, samples=361, variable=\t]
    ({(0.5 + UniGeoExtra(\t))*cos(\t)}, {(0.5 + UniGeoExtra(\t))*sin(\t)});
  \draw[-{Stealth[length=5pt]}, blue!75!cyan, line width=1pt] (axis cs:-0.78,-0.72) -- (axis cs:-0.48,-0.72);
  \node[font=\scriptsize] at (axis cs:0,0) {obstacle};
  \node[font=\scriptsize] at (axis cs:-0.62,0.68) {$\partial\mathcal{C}$};
  \draw[black!60] (axis cs:-0.57,0.61) -- (axis cs:-0.44,0.45);
  \node[font=\scriptsize, gray!50!black, anchor=west] at (axis cs:{0.62*cos(80)+0.02},{0.62*sin(80)}) {$80^\circ$};
\end{axis}
\begin{axis}[name=uniB, at={(uniA.east)}, anchor=west, xshift=2.1cm, width=0.42\linewidth, height=0.30\linewidth, scale only axis,
    xmin=0, xmax=180, ymin=0, ymax=0.16, xtick={0,45,80,90,135,180},
    xticklabels={$0$,$45$,$80$,,$135$,$180$},
    ytick={0,0.05,0.1,0.15}, tick label style={font=\scriptsize},
    yticklabel style={/pgf/number format/fixed, /pgf/number format/precision=2},
    xlabel={$\arccos\zeta$ (deg)},
    ylabel={$d - r_o$ (m)},
    every axis plot/.append style={no markers}]
  \addplot[draw=none, fill=red!12, domain=80:180, samples=101] {UniGeoExtra(x)} \closedcycle;
  \addplot[gray, dashed, semithick] coordinates {(80,0) (80,0.16)};
  \addplot[gray, densely dotted, semithick] coordinates {(90,0) (90,0.16)};
  \addplot[black, line width=1pt, domain=0:180, samples=181] {UniGeoExtra(x)};
  \node[font=\scriptsize, anchor=north west, gray!50!black, rotate=90] at (axis cs:91.5,0.03) {tangent heading};
  \node[font=\scriptsize, red!60!black] at (axis cs:143,0.025) {extra clearance};
\end{axis}
\node[anchor=north, font=\normalsize] at (uniA.south |- uniB.outer south)
  {\advance\csname c@figure\endcsname by 1\relax\refstepcounter{subfigure}\label{fig:uni_geom_a}\subfigurelabel{\thesubfigure}};
\node[anchor=north, font=\normalsize] at (uniB.south |- uniB.outer south)
  {\advance\csname c@figure\endcsname by 1\relax\refstepcounter{subfigure}\label{fig:uni_geom_b}\subfigurelabel{\thesubfigure}};
\end{tikzpicture}%
%
        }
    \end{figure}
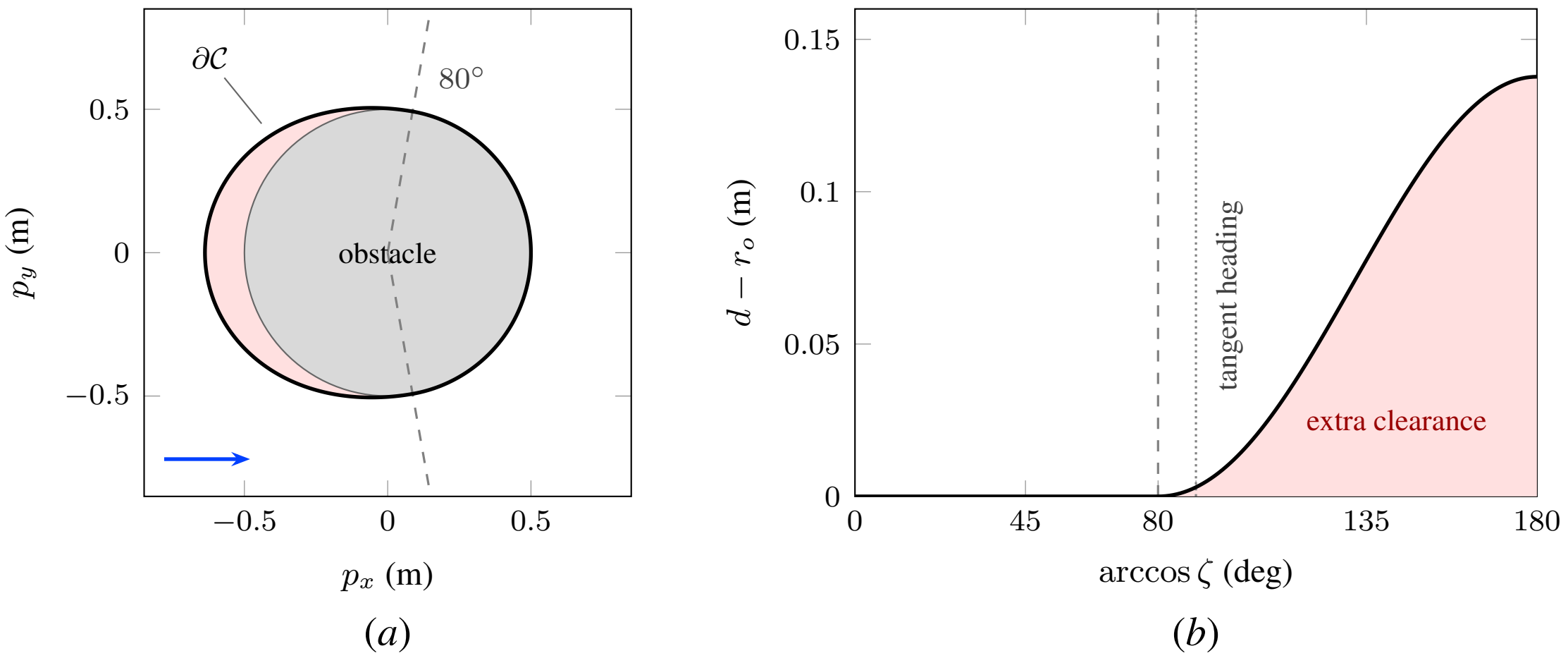

    \paragraph{Unicycle.}
    A unicycle with position $\mathbf{p}$, heading $\theta$, speed $v$ and turning rate $\omega$ moves in the flow field $\mathbf{w}$,
    \begin{equation}\label{eq:unicycle}
        \dot{\mathbf{p}} = v \begin{bmatrix} \cos\theta \\ \sin\theta \end{bmatrix} + \mathbf{w}(\mathbf{p}), \qquad \dot{\theta} = \omega,
    \end{equation}
    an instance of \eqref{eq:system} with $\mathbf{x} = [\mathbf{p}^\top \;\, \theta]^\top$, $\mathbf{u} = [v \;\, \omega]^\top$, $n = 3$ and $m = 2$. The unicycle must avoid a disk of radius $r_o$ centered at the origin. A barrier that depends on position alone, such as $\|\mathbf{p}\| - r_o$, gives $\mathcal{L}_{\mathbf{g}_2} h \equiv 0$, so only the speed channel has authority, and it loses it at every heading tangent to a level set of $h$, a set of headings that the uncertainty inflates into a band of adversarial ones (Fig.~\ref{fig:ContChnlVia}). We therefore let the barrier depend on the heading. With $d \triangleq \|\mathbf{p}\|$ and $\zeta \triangleq \mathbf{p}^\top [\cos\theta \;\, \sin\theta]^\top / d$ the cosine of the angle between the heading and the outward normal, define, for $d > 0$,
    \begin{equation}\label{eq:uni-cbf}
        h(\mathbf{x}) = d - r_o - \mu \max(0,\, c - \zeta)^{\nu}, \qquad \mu > 0, \quad c \in (0, 1), \quad \nu > 1.
    \end{equation}
    The last term is active only when the vehicle heads toward the obstacle beyond the threshold $\zeta = c$, so $\mathcal{C} \subseteq \{d \geq r_o\}$, and every heading is safe once $d \geq r_o + \mu (1 + c)^{\nu}$. For a fixed heading, $\partial\mathcal{C}$ thus coincides with the boundary of the obstacle where the vehicle heads away from it, and lies further out where it heads toward it or nearly tangentially (Fig.~\ref{fig:uni_geom_a}), by a clearance that grows with the angle between the heading and the outward normal (Fig.~\ref{fig:uni_geom_b}). Because $c > 0$, $h$ depends on the heading around the tangent headings $\zeta = 0$, so the turning channel has authority wherever the speed channel has none. For $\nu \geq 2$, $h$ has a locally Lipschitz gradient, nonzero wherever $d > 0$. In simulation, $r_o = 0.5$, $c = \cos 80^\circ$, $\mu = 0.1$, $\nu = 2$, $\alpha(s) = 15\, s$, $\mathbf{H} = \textup{diag}(1, 50)$ and $\mathbf{x}(0) = [-1.3 \;\, {-1} \;\, 0]^\top$. As $\mathcal{C}$ is unbounded, we rely on Remark~\ref{rem:noncompact}, with the workspace $\mathcal{A} = \{\mathbf{x} : \|\mathbf{p} - \mathbf{p}_v\| \leq M/\Omega \approx 7\}$ (Appendix~\ref{app:sim}), which the trajectory, steered by the nominal controller, never leaves.

    No constant prior box certifies $h$ from $t = 0$. Validity on $\mathcal{A}$, which contains every heading, forces $\RG_{11}, \RG_{21} \supseteq [-1, 1]$, so the speed channel is adversarial everywhere. At headings with $\zeta \geq c$, where $\partial_\theta h = 0$, the condition of Definition~\ref{def:dircbf} thus reduces to $b > 0$, which fails near $\partial\mathcal{C}$, as any constant $\Rf$ valid on $\mathcal{A}$ contains drift toward the obstacle. We therefore run DIR-CBF~II, starting from uninformative prior boxes. As $\partial\mathcal{C}$ is unbounded and only partly covered by the data, no deferred certificate applies, and the run relies on the trajectory-wise certificate.

\begin{figure}[t]
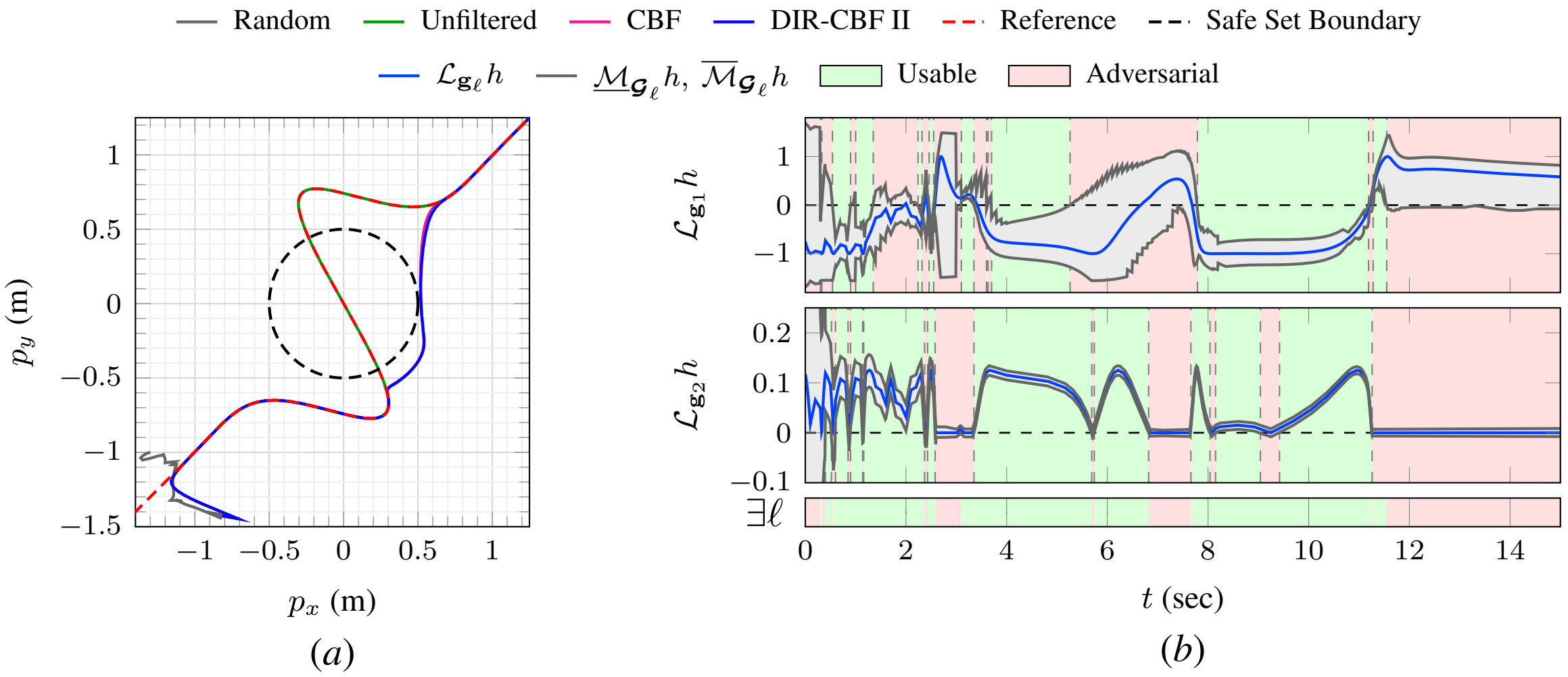

        \floatconts{fig:uni}
        {\caption{Unicycle. \subfigurelabel{a} Paths. \subfigurelabel{b} Interval of $\mathcal{L}_{\mathbf{g}_\ell} h$ (gray) and its true value along the DIR-CBF~II run; the bottom bar is green whenever some channel is usable.}}
        {%
            \SimLegendUnicyclePaths\par
            \SimLegendFeas\par\smallskip
            {\renewcommand{\SimSlotWidth}{0.39\linewidth}%
            \SimSlot{\subfigure[][t]{\label{fig:uni_path}\SimPathsUnicycle[xlim={-1.40}{1.25}, ylim={-1.5}{1.25}, marker=false]}}}\hfill
            {\renewcommand{\SimSlotWidth}{0.57\linewidth}%
            \SimSlot{\subfigure[][t]{\label{fig:uni_feas}\SimFeas[ylim 1={-1.8}{1.8}, ylim 2={-0.1}{0.25}]{U}{Dir}}}}%
        }
    \end{figure}

    Without filtering, the vehicle cuts through the obstacle (Fig.~\ref{fig:uni_path}), whereas both the CBF-QP and the DIR-CBF-QP keep it outside, with nearly identical clearance ($\min \|\mathbf{p}\| \approx 0.52$). The speed channel is adversarial whenever the heading is close to tangent to the level sets of $h$, and the turning channel then retains authority (Fig.~\ref{fig:uni_feas}). Periods without a usable channel occur only away from the obstacle, mostly after it has been passed, where $b > 0$, so the filter remains feasible throughout and the run is certified.

    \begin{figure}[t]
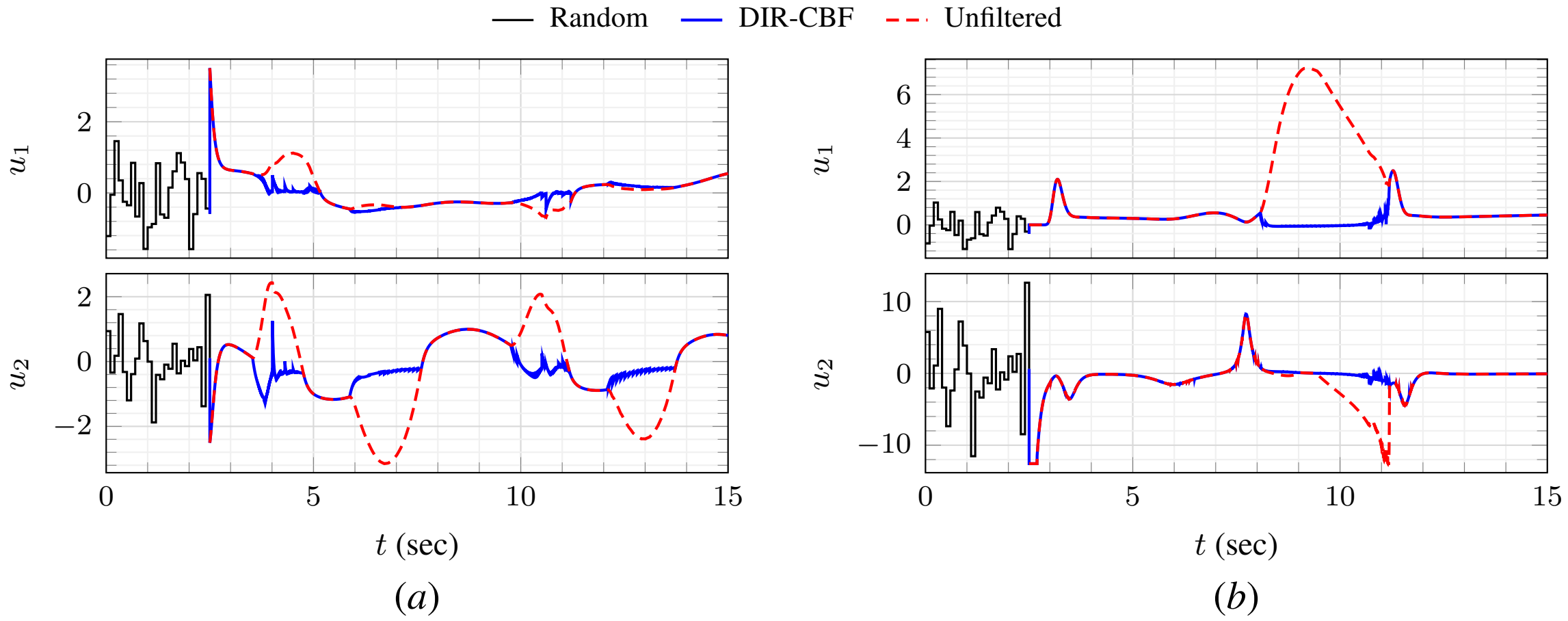

        \floatconts{fig:inputs}
        {\caption{Inputs of \subfigurelabel{a} the planar vehicle under DIR-CBF~I and \subfigurelabel{b} the unicycle under DIR-CBF~II: random inputs on $[0, 2.5)$, then the filtered inputs and the nominal inputs they filter.}}
        {%
            \SimLegendInputs\par\smallskip
            \SimSlot{\subfigure[][t]{\label{fig:planar_inputs}\SimInputs{P}{DirI}}}\hfill
            \SimSlot{\subfigure[][t]{\label{fig:uni_inputs}\SimInputs{U}{Dir}}}%
        }
    \end{figure}

    \paragraph{Filtered inputs.}
    Fig.~\ref{fig:inputs} shows the inputs applied by the DIR-CBF filter and the nominal inputs it filters. The filtered input equals the nominal one whenever $\mathbf{u}_n(\mathbf{x}) \in P^i(\mathbf{x})$, and in both runs this fails only while the nominal controller drives the state toward $\partial\mathcal{C}$. For the planar vehicle, this happens on four intervals, each beginning shortly before the reference leaves $\mathcal{C}$ and ending about when it returns. The visible steps of the filtered inputs occur at the updates of the inclusion and bring them closer to the nominal inputs. Since $P^i \subseteq P^{i+1}$ at each state (Theorem~\ref{thm:main_BT}), the $\mathbf{H}$-weighted projection of $\mathbf{u}_n$ onto $P^{i+1}$ is at least as close to $\mathbf{u}_n$ as that onto $P^i$. For the unicycle, the filter acts only while the reference crosses the obstacle, for $t \in [8.1, 11.2]$. It keeps the speed below $2.5$ and the turning rate within $[-2.2, 1.2]$, whereas the nominal controller demands speeds up to $7.2$ and saturates the turning rate at $-4\pi$.

\FloatBarrier %
\section{Conclusion}\label{sec:conclusion}
    We introduced DIR-CBFs, which impose the barrier condition in the worst case over an interval-valued differential inclusion learned on the fly from a single trajectory. The robust condition depends on the input vector fields only through the midpoint and radius of each channel's Lie-derivative interval, so that the loss of control authority is characterized channel-wise and the safety filter remains a QP. Because the inclusion can only shrink as data accumulate, a DIR-CBF remains a DIR-CBF for every later inclusion, and controllers recomputed on the fly render the safe set forward invariant, while difference-quotient data make these guarantees compatible with discontinuous inputs. Without side information near the boundary, a guarantee on the whole safe set is deferred until the inclusion has tightened, although feasibility of the filter still certifies each run along its trajectory; this motivates choosing the initial inputs so as to certify the barrier as early as possible, in the spirit of the exploration of \citet{capone2025learning}. Further directions are constraints of higher relative degree \citep{xiao2022high, tan2022high}, for which the safe set need not be contained in the set on which the dynamics are learned, bounded inputs, and less conservative transport of the enclosures between data points.

\acks{The authors would like to acknowledge the Swedish Research Council (VR, grant 2024-04905), the Centre for Interdisciplinary Mathematics (CIM) at Uppsala University, and the Competence Center SEDDIT (Sensor Informatics and Decision making for the DIgital Transformation), supported by Sweden's Innovation Agency Vinnova.}

\bibliography{references}

\appendix
\section{Proofs and Further Remarks for Section~\ref{sec:main}}\label{app:proofs}
    \paragraph{Carath\'eodory solutions.}
    Given a locally essentially bounded input $\mathbf{u}(\cdot)$, a solution of \eqref{eq:system} on an interval $I \ni 0$ is a locally absolutely continuous $\mathbf{x} : I \to \mathbb{R}^n$ satisfying \eqref{eq:system} for almost every $t \in I$, or, equivalently, $\mathbf{x}(t) = \mathbf{x}(0) + \int_0^t [\mathbf{f}(\mathbf{x}(s)) + \mathbf{G}(\mathbf{x}(s))\mathbf{u}(s)]\, \textup{d}s$ for all $t \in I$ \citep[Chapter~1]{filippov1988differential}. As $\mathbf{f}$ and $\mathbf{G}$ are locally Lipschitz, the right-hand side of \eqref{eq:system} is then measurable in $t$ and locally Lipschitz in $\mathbf{x}$ with a locally integrable constant, so that a unique maximal solution exists for every $\mathbf{x}(0)$ \citep[Chapter~1]{filippov1988differential}. The same holds for the closed loop under a feedback $\boldsymbol{\pi}$ with the regularity assumed in Section~\ref{sec:problem}, whose right-hand side $\mathbf{f}(\mathbf{x}) + \mathbf{G}(\mathbf{x})\boldsymbol{\pi}(t, \mathbf{x})$ has these properties on $[0, \infty) \times \mathcal{D}$.

    \begin{proofof}{Theorem~\ref{thm:dircbf-inv}}
        (i)~As $\mathbf{x}$ and $h$ are continuous, $t \mapsto h(\mathbf{x}(t))$ is continuous on $[0, T)$, and, as $h$ is $C^1$ on $\mathcal{O}$, it is absolutely continuous on every compact interval on which $\mathbf{x}$ remains in $\mathcal{O}$. For a.e.\ $t$ with $\mathbf{x}(t) \in \mathcal{O}$, validity at $\mathbf{x}(t)$ gives $\mathbf{f}(\mathbf{x}(t)) \in \bmc{F}(\mathbf{x}(t))$ and $\mathbf{G}(\mathbf{x}(t)) \in \bmc{G}(\mathbf{x}(t))$, so
        \begin{equation}\label{eq:hdot}
            \dot{h} + \alpha(h) = \psi(\mathbf{x}, \mathbf{u}, \mathbf{f}(\mathbf{x}), \mathbf{G}(\mathbf{x})) \geq \min_{\mathbf{f} \in \bmc{F},\, \mathbf{G} \in \bmc{G}} \psi(\mathbf{x}, \mathbf{u}, \mathbf{f}, \mathbf{G}) \geq 0
        \end{equation}
        by \eqref{eq:OtF-CBF_IC} and $\mathbf{u}(t) \in P(\mathbf{x}(t))$. Suppose, for contradiction, that $h(\mathbf{x}(s_1)) < 0$ for some $s_1 \in [0, T)$, and let $s_0 \triangleq \sup\{ t \in [0, s_1] : h(\mathbf{x}(t)) \geq 0 \}$, well defined since $h(\mathbf{x}(0)) \geq 0$. By continuity, $h(\mathbf{x}(s_0)) = 0$, so $s_0 < s_1$, and $h(\mathbf{x}(t)) < 0$ on $(s_0, s_1]$. As $\mathbf{x}(s_0) \in \mathcal{C} \subseteq \mathcal{O}$ and $\mathcal{O}$ is open, there is $\varepsilon \in (0, s_1 - s_0]$ with $\mathbf{x}(t) \in \mathcal{O}$ on $[s_0, s_0 + \varepsilon]$, where \eqref{eq:hdot} gives $\dot{h} \geq -\alpha(h) > 0$ a.e. Absolute continuity on $[s_0, s_0 + \varepsilon]$ then gives $h(\mathbf{x}(s_0 + \varepsilon)) > h(\mathbf{x}(s_0)) = 0$, a contradiction. Hence $\mathbf{x}(t) \in \mathcal{C}$ for all $t \in [0, T)$.

        (ii)~By hypothesis, the worst-case Lie derivatives \eqref{eq:worstcase}, and hence $b$, $\boldsymbol{\gamma}$ and $\boldsymbol{\rho}$, are continuous on $\mathcal{O}$. Fix $\bar{\mathbf{x}} \in \mathcal{O}$. If some channel $\ell$ is usable at $\bar{\mathbf{x}}$, there are a neighborhood $\mathcal{N} \subseteq \mathcal{O}$ of $\bar{\mathbf{x}}$ and constants $c > 0$, $B \geq 0$ and $\sigma \in \{-1, 1\}$ with $|\gamma_\ell| - \rho_\ell \geq c$, $\textup{sgn}\, \gamma_\ell = \sigma$ and $b \geq -B$ on $\mathcal{N}$, so that the constant input $\sigma (B/c)\, \mathbf{e}_\ell$, with $\mathbf{e}_\ell$ the $\ell$-th unit vector, gives $b + (|\gamma_\ell| - \rho_\ell) B/c \geq 0$ in \eqref{eq:worstcase-midrad} and thus lies in $P(\mathbf{x})$ for all $\mathbf{x} \in \mathcal{N}$. Otherwise, $b(\bar{\mathbf{x}}) > 0$ by Definition~\ref{def:dircbf}, and $\mathbf{u} = \mathbf{0}$ lies in $P$ on a neighborhood of $\bar{\mathbf{x}}$ on which $b > 0$. Let $\{\varphi_q\}$ be a smooth partition of unity on $\mathcal{O}$ subordinate to these neighborhoods, with associated constant inputs $\mathbf{u}_q$, and set $\boldsymbol{\pi} \triangleq \sum_q \varphi_q \mathbf{u}_q$, which is smooth. Each $\boldsymbol{\pi}(\mathbf{x})$ is a convex combination of points of $P(\mathbf{x})$, which is convex as a superlevel set of the concave map $\mathbf{u} \mapsto b + \boldsymbol{\gamma}\, \mathbf{u} - \boldsymbol{\rho}\, |\mathbf{u}|$, so $\boldsymbol{\pi}(\mathbf{x}) \in P(\mathbf{x})$.

        Now let $\boldsymbol{\pi}$ be any locally Lipschitz map with values in $P$ on $\mathcal{O}$. A maximal closed-loop solution $\mathbf{x} : [0, t_{\max}) \to \mathcal{O}$ with $\mathbf{x}(0) \in \mathcal{C}$ solves \eqref{eq:system} with the continuous input $\mathbf{u}(t) = \boldsymbol{\pi}(\mathbf{x}(t)) \in P(\mathbf{x}(t))$, and $(\bmc{F}, \bmc{G})$ is valid on $\mathbf{x}([0, t_{\max})) \subseteq \mathcal{O}$, so (i) with $T = t_{\max}$ gives $\mathbf{x}(t) \in \mathcal{C}$ on $[0, t_{\max})$. If $\mathcal{C}$ is compact, the solution thus remains in the compact set $\mathcal{C} \subseteq \mathcal{O}$, whereas a maximal solution with finite $t_{\max}$ leaves every compact subset of $\mathcal{O}$, so $t_{\max} = \infty$.
    \end{proofof}

    \begin{proofof}{Proposition~\ref{prop:explicit}}
        Let $\Phi(\mathbf{u}) \triangleq b + \boldsymbol{\gamma}\, \mathbf{u} - \boldsymbol{\rho}\, |\mathbf{u}|$, so that $P = \{\Phi \geq 0\}$ and $\varphi(\lambda) = \Phi(\mathbf{u}(\lambda))$. For $\lambda \geq 0$, the Lagrangian $\mathcal{J}_\lambda(\mathbf{u}) \triangleq \tfrac{1}{2}\|\mathbf{u} - \mathbf{u}_n\|_\mathbf{H}^2 - \lambda \Phi(\mathbf{u})$ is strictly convex, since $\mathbf{H} \succ 0$ and $\boldsymbol{\rho} \geq \mathbf{0}$, and separable, since $\mathbf{H}$ is diagonal. Up to a constant, its $\ell$-th summand is $\tfrac{\eta_\ell}{2} (u_\ell - u_{n,\ell} - \lambda \gamma_\ell / \eta_\ell)^2 + \lambda \rho_\ell |u_\ell|$, whose unique minimizer is the soft-thresholding \eqref{eq:explicit}, the proximal operator of $(\lambda \rho_\ell / \eta_\ell)|\cdot|$ at $u_{n,\ell} + \lambda \gamma_\ell / \eta_\ell$ \citep[Section~6.5]{parikh2014proximal}. Hence $\mathbf{u}(\lambda)$ is the unique minimizer of $\mathcal{J}_\lambda$.

        Each $u_\ell(\cdot)$ is continuous and piecewise affine. Indeed, with the affine $v_\ell(\lambda) \triangleq u_{n,\ell} + \lambda \gamma_\ell / \eta_\ell$, we have $u_\ell = 0$ wherever $|v_\ell| \leq \lambda \rho_\ell / \eta_\ell$, and $u_\ell = v_\ell - \textup{sgn}(v_\ell)\, \lambda \rho_\ell / \eta_\ell$ otherwise. If $\rho_\ell > 0$, then $v_\ell \neq 0$ on every interval of $\lambda > 0$ on which $|v_\ell| > \lambda \rho_\ell / \eta_\ell$, so $\textup{sgn}(v_\ell)$, and hence the sign of $u_\ell$, is constant there. In particular, the zeros of $v_\ell$ are not breakpoints, as $u_\ell$ vanishes near them, and breakpoints occur only where $|v_\ell| - \lambda \rho_\ell / \eta_\ell$ changes sign, i.e., at the positive values among $\lambda = -\eta_\ell u_{n,\ell} / \Mlo{\bmc{G}_\ell} h$ and $\lambda = -\eta_\ell u_{n,\ell} / \Mhi{\bmc{G}_\ell} h$. If $\rho_\ell = 0$, then $u_\ell = v_\ell$ is affine. The contribution $\gamma_\ell u_\ell - \rho_\ell |u_\ell|$ of channel $\ell$ to $\varphi$, which is affine in $u_\ell$ of fixed sign and linear in $u_\ell$ if $\rho_\ell = 0$, is therefore affine between consecutive breakpoints. Hence $\varphi$ is continuous and piecewise affine with at most $2m$ breakpoints. For $0 \leq \lambda_1 < \lambda_2$, optimality gives $\mathcal{J}_{\lambda_1}(\mathbf{u}(\lambda_1)) \leq \mathcal{J}_{\lambda_1}(\mathbf{u}(\lambda_2))$ and $\mathcal{J}_{\lambda_2}(\mathbf{u}(\lambda_2)) \leq \mathcal{J}_{\lambda_2}(\mathbf{u}(\lambda_1))$, and adding the two yields $(\lambda_2 - \lambda_1)(\varphi(\lambda_2) - \varphi(\lambda_1)) \geq 0$, i.e., $\varphi$ is nondecreasing.

        If $\varphi(0) \geq 0$, set $\lambda^\ast = 0$. Otherwise, Definition~\ref{def:dircbf} gives $\bar{\mathbf{u}}$ with $\Phi(\bar{\mathbf{u}}) > 0$, namely $\bar{\mathbf{u}} = \mathbf{0}$ if $b > 0$ and $\bar{\mathbf{u}} = t\, \textup{sgn}(\gamma_\ell)\, \mathbf{e}_\ell$ for a usable channel $\ell$ and large $t$. As $\mathcal{J}_\lambda(\mathbf{u}(\lambda)) \leq \mathcal{J}_\lambda(\bar{\mathbf{u}})$, we get $\varphi(\lambda) \geq \Phi(\bar{\mathbf{u}}) - \|\bar{\mathbf{u}} - \mathbf{u}_n\|_\mathbf{H}^2 / (2\lambda)$, which is positive for large $\lambda$. Since $\varphi(0) < 0$, continuity then gives a root of $\varphi$ in $(0, \infty)$; let $\lambda^\ast > 0$ be any root. In both cases $\lambda^\ast \varphi(\lambda^\ast) = 0$ and $\mathbf{u}(\lambda^\ast) \in P$, and, since $\lambda^\ast \Phi \geq 0$ on $P$, for every $\mathbf{u} \in P$,
        \begin{equation*}
            \tfrac{1}{2}\|\mathbf{u} - \mathbf{u}_n\|_\mathbf{H}^2 \geq \mathcal{J}_{\lambda^\ast}(\mathbf{u}) \geq \mathcal{J}_{\lambda^\ast}(\mathbf{u}(\lambda^\ast)) = \tfrac{1}{2}\|\mathbf{u}(\lambda^\ast) - \mathbf{u}_n\|_\mathbf{H}^2.
        \end{equation*}
        Thus $\mathbf{u}(\lambda^\ast)$ is the projection of $\mathbf{u}_n$ onto $P$, which is the $\mathbf{u}$-component of the solution of \eqref{eq:qp}.
    \end{proofof}

    \begin{proofof}{Theorem~\ref{thm:valid}}
        Call a set of triples $\Ecal = \{(\mathbf{x}^\iota, C^\iota_\mathcal{F}, C^\iota_\mathcal{G})\}_\iota$ \emph{valid} if $\mathbf{f}(\mathbf{x}^\iota) \in C^\iota_\mathcal{F}$ and $\mathbf{G}(\mathbf{x}^\iota) \in C^\iota_\mathcal{G}$ for every $\iota$. If $\Ecal$ is valid, its data points lie in $\mathcal{A}$, and $\mathbf{x} \in \mathcal{A}$, then, for each triple, $|f_k(\mathbf{x}) - f_k(\mathbf{x}^\iota)| \leq L_{f_k} \|\mathbf{x} - \mathbf{x}^\iota\|$ gives $f_k(\mathbf{x}) \in C^\iota_{\mathcal{F}_k} + L_{f_k} \|\mathbf{x} - \mathbf{x}^\iota\| [-1, 1]$, and $f_k(\mathbf{x}) \in \Rf_k$ by validity of the prior box, so that $\mathbf{f}(\mathbf{x}) \in \Fbold(\mathbf{x}, \Ecal)$, and likewise $\mathbf{G}(\mathbf{x}) \in \Gbold(\mathbf{x}, \Ecal)$. By consistency, every data point lies in $\mathcal{A}$, so the inputs $\mathcal{F}^\iota$, $\mathcal{G}^\iota$ of every call of $\mathsf{UpdateSets}$ made from a valid set of triples contain $\mathbf{f}(\mathbf{x}^\iota)$, $\mathbf{G}(\mathbf{x}^\iota)$, and so, by consistency and the mechanism of Section~\ref{subsec:learning}, do its outputs. Since the prior boxes are valid at $\mathbf{x}^0 \in \mathcal{A}$, $\Ecal_0$ is valid, and induction over the steps of Algorithm~\ref{algo:approx} shows that every set of triples it forms is valid, and the first part applied to the output $\Ecal_i$ gives the claim. The algorithm thus relies on the data only through $\mathbf{u}^\iota$ and the enclosure property of $\mathcal{Z}^\iota$, which is why consistency can replace the derivative measurements of \citet[Theorem~1]{djeumou2021onthefly}.
    \end{proofof}

    \begin{proofof}{Lemma~\ref{lem:nested}}
        We use two auxiliary facts. First \citep{moore1966interval}, if $\mathcal{I} \subseteq \mathcal{I}'$, $\mathcal{J} \subseteq \mathcal{J}'$ in $\mathbb{IR}$ and $c \in \mathbb{R}$, then $\mathcal{I} \pm \mathcal{J} \subseteq \mathcal{I}' \pm \mathcal{J}'$, $c\mathcal{I} \subseteq c\mathcal{I}'$ and $\mathcal{I} \cap \mathcal{J} \subseteq \mathcal{I}' \cap \mathcal{J}'$. Second, let $\Ecal_A = \{(\mathbf{x}^\iota, C^\iota_\mathcal{F}[A], C^\iota_\mathcal{G}[A])\}_{\iota=0}^{i}$ and $\Ecal_B = \{(\mathbf{x}^\iota, C^\iota_\mathcal{F}[B], C^\iota_\mathcal{G}[B])\}_{\iota=0}^{i+1}$ be sets of triples with the same data points $\mathbf{x}^\iota$ for $\iota \leq i$. If $C^\iota_\mathcal{F}[B] \subseteq C^\iota_\mathcal{F}[A]$ and $C^\iota_\mathcal{G}[B] \subseteq C^\iota_\mathcal{G}[A]$ for all $\iota \leq i$, then $\Fbold(\mathbf{x}, \Ecal_B) \subseteq \Fbold(\mathbf{x}, \Ecal_A)$ and $\Gbold(\mathbf{x}, \Ecal_B) \subseteq \Gbold(\mathbf{x}, \Ecal_A)$ for every $\mathbf{x}$. Indeed, with $\Delta_{\iota,k} \triangleq L_{f_k} \|\mathbf{x} - \mathbf{x}^\iota\| [-1, 1]$,
        \begin{equation*}
            \begin{split}\Fbold_k(\mathbf{x}, \Ecal_B) &= \Rf_k \cap \bigcap_{\iota=0}^{i+1} \big( C^\iota_{\mathcal{F}_k}[B] + \Delta_{\iota,k} \big)
            \subseteq \Rf_k \cap \bigcap_{\iota=0}^{i} \big( C^\iota_{\mathcal{F}_k}[B] + \Delta_{\iota,k} \big)
            \\ &\subseteq \Rf_k \cap \bigcap_{\iota=0}^{i} \big( C^\iota_{\mathcal{F}_k}[A] + \Delta_{\iota,k} \big) = \Fbold_k(\mathbf{x}, \Ecal_A),\end{split}
        \end{equation*}
        and similarly for $\Gbold$.

        Now suppose $\mathcal{F} \subseteq \mathcal{F}'$ and $\mathcal{G} \subseteq \mathcal{G}'$, and let $(C_\mathcal{F}, C_\mathcal{G})$ and $(C'_\mathcal{F}, C'_\mathcal{G})$ be the outputs of $\mathsf{UpdateSets}$ for the same datum $(\mathbf{z}, \mathbf{u}, \bar{\mathbf{D}})$ with $(\mathcal{F}, \mathcal{G})$ and $(\mathcal{F}', \mathcal{G}')$, respectively. By the first fact, $\mathcal{Y}_k = \sum_\ell \mathcal{G}_{k\ell} u_\ell \subseteq \mathcal{Y}'_k$, hence $C_{\mathcal{F}_k} = \mathcal{F}_k \cap (\mathcal{Z}_k - \mathcal{Y}_k) \subseteq C'_{\mathcal{F}_k}$ and $\mathcal{S}_{k,0} = (\mathcal{Z}_k - C_{\mathcal{F}_k}) \cap \mathcal{Y}_k \subseteq \mathcal{S}'_{k,0}$. For the induction on $\ell$, suppose $\mathcal{S}_{k,\ell-1} \subseteq \mathcal{S}'_{k,\ell-1}$, and note that $\mathcal{Q}_{k,\ell} \subseteq \mathcal{Q}'_{k,\ell}$ by the first fact. If $u_\ell \neq 0$, then $\mathcal{S}_{k,\ell-1} - \mathcal{Q}_{k,\ell} \subseteq \mathcal{S}'_{k,\ell-1} - \mathcal{Q}'_{k,\ell}$ and $\mathcal{G}_{k\ell} u_\ell \subseteq \mathcal{G}'_{k\ell} u_\ell$, so intersecting and scaling by $1/u_\ell$ gives $C_{\mathcal{G}_{k\ell}} \subseteq C'_{\mathcal{G}_{k\ell}}$. If $u_\ell = 0$, then $C_{\mathcal{G}_{k\ell}} = \mathcal{G}_{k\ell} \subseteq \mathcal{G}'_{k\ell} = C'_{\mathcal{G}_{k\ell}}$. In both cases, the first fact gives $\mathcal{S}_{k,\ell} \subseteq \mathcal{S}'_{k,\ell}$, which completes the induction. Therefore
        \begin{equation}\label{eq:UpSet_Iso}
            (\mathcal{F}, \mathcal{G}) \subseteq (\mathcal{F}', \mathcal{G}') \implies \mathsf{UpdateSets}(\mathbf{z}, \mathbf{u}, \mathcal{F}, \mathcal{G}, \bar{\mathbf{D}}) \subseteq \mathsf{UpdateSets}(\mathbf{z}, \mathbf{u}, \mathcal{F}', \mathcal{G}', \bar{\mathbf{D}}).
        \end{equation}
        Let $\Tcal_{i+1} = \Tcal_i \cup \{(\mathbf{x}^{i+1}, \mathbf{z}^{i+1}, \mathbf{u}^{i+1}, \bar{\mathbf{D}}^{i+1})\}$, and denote by $C^\iota[i, j] \triangleq (C^\iota_\mathcal{F}[i, j], C^\iota_\mathcal{G}[i, j])$ the enclosures held after the $j$-th sweep of the repeat-loop in the run on $\Tcal_i$, with $j = 0$ referring to the end of the first pass, and by $\Ecal_i[j]$ the corresponding set of triples. The first pass processes the data in order and datum $i+1$ last, so $C^\iota[i+1, 0] = C^\iota[i, 0]$ for $\iota \leq i$. Suppose $\Ecal_i[j-1]$ and $\Ecal_{i+1}[j-1]$ satisfy the hypothesis of the second fact. Then, for $\iota \leq i$, the inputs of $\mathsf{UpdateSets}$ in sweep $j$ satisfy $\mathcal{F}^\iota[i+1, j] \subseteq \mathcal{F}^\iota[i, j]$ and $\mathcal{G}^\iota[i+1, j] \subseteq \mathcal{G}^\iota[i, j]$, and \eqref{eq:UpSet_Iso} gives $C^\iota[i+1, j] \subseteq C^\iota[i, j]$, so that $\Ecal_i[j]$ and $\Ecal_{i+1}[j]$ again satisfy that hypothesis. By induction, $C^\iota[i+1, j] \subseteq C^\iota[i, j]$ for all $j \geq 0$ and $\iota \leq i$. Moreover, each sweep can only shrink the enclosures: the terms of \eqref{eq:FG} for datum $\iota$, whose inflation vanishes at $\mathbf{x}^\iota$, give $\mathcal{F}^\iota[\cdot, j] \subseteq C^\iota_\mathcal{F}[\cdot, j-1]$ and $\mathcal{G}^\iota[\cdot, j] \subseteq C^\iota_\mathcal{G}[\cdot, j-1]$, and $\mathsf{UpdateSets}$ returns subsets of its inputs. Hence, if the runs stop after $N_i$ and $N_{i+1} \geq N_i$ sweeps, respectively --- in particular if both are run to their fixed points, since a fixed point is preserved by further sweeps --- then $C^\iota[i+1, N_{i+1}] \subseteq C^\iota[i+1, N_i] \subseteq C^\iota[i, N_i]$ for $\iota \leq i$, and the second fact yields the claim.
    \end{proofof}

    \begin{proofof}{Theorem~\ref{thm:main_BT}}
        The barrier claim holds for $i = 0$ by hypothesis, with $P^0 \neq \varnothing$ on $\mathcal{O}$. Lemma~\ref{lem:nested} gives $\mathsf{F}^{i+1} \subseteq \mathsf{F}^i$ and $\mathsf{G}^{i+1} \subseteq \mathsf{G}^i$ on $\mathcal{A} \supseteq \mathcal{O}$, and Lemma~\ref{lem:persist} with $\mathcal{D} = \mathcal{O}$ propagates the barrier property and $P^i \subseteq P^{i+1}$; induction on $i$ gives the chain.

        By Theorem~\ref{thm:valid}, every $(\mathsf{F}^i, \mathsf{G}^i)$ is valid on $\mathcal{A} \supseteq \mathcal{O}$. The endpoints of $\mathsf{F}^0$ and $\mathsf{G}^0$ are locally Lipschitz, being maxima and minima of finitely many such functions in \eqref{eq:FG}, so their worst-case Lie derivatives \eqref{eq:worstcase} are continuous on $\mathcal{O}$, and Theorem~\ref{thm:dircbf-inv}(ii) guarantees the existence of $\boldsymbol{\pi}^0$.

        Let $\mathbf{x} : [0, t_{\max}) \to \mathcal{O}$ be a maximal closed-loop solution with $\mathbf{x}(0) \in \mathcal{C}$. Since $\boldsymbol{\pi}^i$ is fixed by the data available at $t_i$, such a solution is constructed interval by interval, and, as each $\boldsymbol{\pi}^i$ is locally Lipschitz and $\{t_i\}$ has no finite accumulation point, $\mathbf{x}$ is a Carath\'eodory solution of \eqref{eq:system} with the locally essentially bounded input \eqref{eq:otf-feedback}. For each $i$ with $t_i < t_{\max}$, let $I_i \triangleq [t_i, t_{i+1}) \cap [0, t_{\max})$. Then $(\mathsf{F}^i, \mathsf{G}^i)$ is valid on $\mathbf{x}(I_i) \subseteq \mathcal{O}$ and $\mathbf{u}(t) \in P^i(\mathbf{x}(t))$ on $I_i$. Hence, if $\mathbf{x}(t_i) \in \mathcal{C}$, Theorem~\ref{thm:dircbf-inv}(i), applied after a shift of time with $(\bmc{F}, \bmc{G}) = (\mathsf{F}^i, \mathsf{G}^i)$, gives $\mathbf{x}(t) \in \mathcal{C}$ on $I_i$, and thus, by continuity of $\mathbf{x}$ and closedness of $\mathcal{C}$, $\mathbf{x}(t_{i+1}) \in \mathcal{C}$ whenever $t_{i+1} < t_{\max}$. As $\mathbf{x}(t_0) = \mathbf{x}(0) \in \mathcal{C}$ and the intervals $I_i$ cover $[0, t_{\max})$, induction on $i$ gives $\mathbf{x}(t) \in \mathcal{C}$ for all $t \in [0, t_{\max})$. If $\mathcal{C}$ is compact, $t_{\max} = \infty$ as in the proof of Theorem~\ref{thm:dircbf-inv}(ii).
    \end{proofof}

    For Remark~\ref{rem:noncompact}, where $\mathcal{C} \not\subseteq \textup{Int}(\mathcal{A})$, the same induction applies with $I_i$ replaced by $I_i \cap [0, T_\mathcal{A})$, where $T_\mathcal{A} \triangleq \inf\{ t \in [0, t_{\max}) : \mathbf{x}(t) \notin \mathcal{A} \}$, since $(\mathsf{F}^i, \mathsf{G}^i)$ is valid on $\mathbf{x}([0, T_\mathcal{A})) \subseteq \mathcal{A}$, and closedness of $\mathcal{C}$ gives $\mathbf{x}(T_\mathcal{A}) \in \mathcal{C}$ if $T_\mathcal{A} < t_{\max}$.

\section{Simulation Details}\label{app:sim}
    Both examples are simulated over $[0, 15]$ in Simulink with \texttt{ode15s} and maximum step $0.01$, and random inputs are applied on $[0, 2.5)$. Table~\ref{tab:sim} lists the parameters of Algorithm~\ref{algo:approx}. The Lipschitz estimates are valid: the true constants are $\Omega \approx 0.16$ for $f_1, f_2$, zero for $f_3$ and for the constant entries of $\mathbf{G}$, one for $g_{11}, g_{21}$ of the unicycle, and at most $1.1 \times 0.6 = 0.66$ for every entry of $\mathbf{G}$ in the planar example. Likewise, $M$ bounds every entry of $\mathbf{f}$ and $\mathbf{G}$ on $\mathcal{A}$, so that the uninformative prior boxes $[-M, M]$ are valid there. Since $|f_k| \leq \Omega \|\mathbf{p} - \mathbf{p}_v\|$ in both examples and $|g_{k\ell}| \leq 1.1$, we take $\mathcal{A} = \{\mathbf{x} : \|\mathbf{p} - \mathbf{p}_v\| \leq M/\Omega\}$, with $M/\Omega \approx 9.5$ for the planar vehicle, whose safe set it contains in its interior, and $M/\Omega \approx 7$ for the unicycle (Section~\ref{sec:sim}).

    \begin{table}[htbp]
        \floatconts{tab:sim}
        {\caption{Parameters of Algorithm~\ref{algo:approx}, with $L_\mathbf{f} \triangleq [L_{f_k}]$ and $L_\mathbf{G} \triangleq [L_{g_{k\ell}}]$. Entries of $L_\mathbf{G}$ not listed are zero.}}
        {%
            \begin{tabular}{lcc}
                \hline
                & Planar vehicle & Unicycle \\
                \hline
                $L_\mathbf{f}$ & $(0.4,\ 0.4)$ & $(0.4,\ 0.4,\ 0.01)$ \\
                $L_\mathbf{G}$ & $L_{g_{k\ell}} = 1.25$ for all $k, \ell$ & $L_{g_{11}} = L_{g_{21}} = 1.1$, \ $L_{g_{32}} = 0.01$ \\
                $M$ & $1.5$ & $1.1$ \\
                \hline
            \end{tabular}
        }
    \end{table}

    \paragraph{Reference paths and nominal controllers.}
    \begin{sloppypar}
    Both references are evaluated at $s \triangleq \max(0, t - 2.5)$, i.e., started when the random-input phase ends. In the planar example, $\mathbf{p}_r(s) = r_P [\sin(\omega_P s) \;\, \sin(2 \omega_P s)]^\top$, a figure-eight through the origin, with $r_P = 0.9$ and $\omega_P = 2\pi/T_P$, $T_P = 12.5$. In the unicycle example, $\mathbf{p}_r(s) = \mathbf{R}_{45^\circ} [v_P s \;\, a_P e^{-b_P \sigma^2} \sin(c_P \sigma)]^\top + \mathbf{p}_{r,0}$, with $\sigma \triangleq v_P s - \Delta x_P / 2$ and $\mathbf{R}_{45^\circ}$ the rotation by $45^\circ$, i.e., a diagonal path whose localized oscillation crosses the obstacle, with $v_P = \Delta x_P / T_P$, $\Delta x_P = 4$, $T_P = 12.5$, $a_P = 1.2$, $b_P = c_P = 3$ and $\mathbf{p}_{r,0} = -[\sqrt{2} \;\, \sqrt{2}]^\top$. Both nominal controllers use the exact dynamics through the desired velocity $\mathbf{v}_d \triangleq \dot{\mathbf{p}}_r - \mathbf{w}(\mathbf{p}) - v_0 \tanh\big((\mathbf{p} - \mathbf{p}_r)/\delta\big)$, with $\tanh$ componentwise, $v_0 = 5$ and $\delta = 0.5$. For the planar vehicle, $\mathbf{u}_n = \mathbf{G}(\mathbf{p})^{-1} \mathbf{v}_d$. For the unicycle, with $\theta_d$ the continuously unwrapped angle of $\mathbf{v}_d$ and $e_\theta \triangleq \theta - \theta_d$, the speed command is $\|\mathbf{v}_d\| \big(1 - |\tanh(45\, e_\theta / \pi)|\big)$, and the turning rate drives $e_\theta$ to zero through a PD law with gains $k_P = 250$ and $k_D = 30$, saturated at $\pm 4\pi$.
    \end{sloppypar}

\end{document}